\documentclass[pdflatex,sn-mathphys-num]{sn-jnl}

\usepackage{graphicx}%
\usepackage{multirow}%
\usepackage{amsmath,amssymb,amsfonts}%
\usepackage{amsthm}%
\usepackage{mathrsfs}%
\usepackage[title]{appendix}%
\usepackage[svgnames]{xcolor}
\usepackage{textcomp}%
\usepackage{manyfoot}%
\usepackage{booktabs}%
\usepackage{algorithm}%
\usepackage{algorithmicx}%
\usepackage{algpseudocode}%
\usepackage{listings}%

\theoremstyle{thmstyleone}%
\theoremstyle{thmstyletwo}%

\theoremstyle{thmstylethree}%

\begin{document}

\title[]{Efficient Orientation Averaging of Proton-Induced Molecular Excitation Cross Sections}

\author{\fnm{Małgorzata M.} \sur{Kuśmierek}}

\author*{\fnm{Michał} \sur{Lesiuk}*}\email{m.lesiuk@uw.edu.pl}

\affil{\orgname{University of Warsaw}, \orgdiv{Faculty of Chemistry},  \orgaddress{\street{Pasteura 1}, \postcode{02-093} \city{Warsaw}, \country{Poland}}}


\abstract{Evaluating orientation-averaged cross sections in semiclassical ion-molecule collisions requires four-dimensional integration over impact parameters and collision geometries, contributing significantly to the costs of such calculations. Here, we benchmark numerical quadrature and symmetry-reduction strategies for proton-induced electronic excitation of gas-phase water within the straight-line impact-parameter framework using a relatively simple model for determination of excitation probabilities. We combine Gauss-Chebyshev radial quadrature with uniform angular product grids, single-center Lebedev-Laikov spherical quadratures with azimuthal trapezoidal integration, and multicenter Becke partitioning. Single-center Lebedev-Laikov grids converge most rapidly and systematically, outperforming uniform Newton-Cotes, multicenter Becke, as well as other methods tested at a preliminary stage. Formalizing point-group symmetry reduction within general time-dependent quantum mechanics for finite Abelian groups, we discuss an algorithm that reduces trajectory counts nearly fourfold. For water, this yields compact grids of 220, 400, and 600 symmetry-unique trajectories meeting 10\%, 5\%, and 1\% accuracy targets across all tested states and velocities, plus a 100-trajectory grid achieving 10\% accuracy when dipole-forbidden transitions are omitted. Additionally, we propose a 100-trajectory grid achieving 10\% accuracy when dipole-forbidden transitions are omitted.}


\maketitle

\section{Introduction}
\label{sec:intro}

Inelastic collisions between molecules and heavy charged particles, such as protons, are important in many areas of basic and applied science, e.g. in radiation oncology~\cite{schardt2010heavy,newhauser2015physics,solov2016nanoscale} and in plasma physics~\cite{janev2013atomic}. In particular, modeling the transformations induced by high-energy protons in water is of interest for hadron therapy~\cite{schardt2010heavy,newhauser2015physics,solov2016nanoscale} or space radiation protection~\cite{durante2011physical}. A microscopic description of such interactions is often obtained using track-structure codes~\cite{nikjoo2006track,friedland2011track,bernal2015track,incerti2018geant4}, which account for various mechanisms of energy deposition. To this end, information is required about the relative likelihoods of excitation, ionization, electron capture (charge transfer), and other processes in a proton-molecule collision. These probabilities are usually calculated using the corresponding partial cross sections, which are critical inputs to track-structure simulations~\cite{dingfelder2000}.

The semiclassical impact-parameter approach is widely used to determine such cross sections from first principles~\cite{bransden1992charge,fritsch1991semiclassical,stolterfoht2013electron}. The interaction with the proton is described by a moving Coulomb potential (or its relativistic counterpart~\cite{eichler2005lectures}), and the proton is typically assumed to follow a straight classical path. These assumptions are commonly made at proton energies of 10-20 keV and above, although the accuracy of the straight-path approximation depends on the range of impact parameters that contributes appreciably to the cross section~\cite{bransden1992charge,Errea1997,illescas2011}. A simulation for a single predefined path of the proton relative to the molecule gives the excitation probability for that particular collision geometry. However, as the proton moves through an isotropic medium such as liquid water or water vapor, it encounters molecules in essentially random orientations with respect to its path. To arrive at an inelastic cross section that can be compared with measurements, e.g. in water vapor~\cite{rudd1985cross,gobet2004ionization,luna2007water} which often serve as well-defined benchmarks, this probability must be averaged over the three angles specifying the orientation of the proton path in the molecular frame and integrated over the impact-parameter magnitude with the appropriate area weighting.

The need for such averaging has long been recognized in the literature, and numerous authors have suggested procedures for carrying it out based on physical arguments, selected quadrature schemes, or other considerations (see Refs.~\cite{errea2007classical,Errea1997,ludde2009nonperturbative,illescas2011,Murakami2012,privett2017exploring,jorge2020multicharged} for representative examples). To our knowledge, a systematic comparison of angular and impact-parameter quadratures for proton-induced excitation of bound electronic states of gas-phase water is still lacking. Therefore, it may also be possible to reduce the computational cost of reaching a specified numerical accuracy in the cross section by minimizing the number of paths that have to be simulated independently. This could be particularly important for the application of high-level electronic-structure methods, where each individual proton trajectory is computationally demanding. The closely related problem of orientational averaging in calculations of observables such as molecular photoelectron angular distributions, photoelectron circular dichroism or solid-state NMR data has received much more attention~\cite{reid2003photoelectron,janssen2013detecting,eden2003computer}. In particular, Blech et al. studied this problem~\cite{Blech2024} in the case where the orientational average involves only the Euler angles that relate the molecular and laboratory frames, see also Ref.~\cite{graf2009sampling} for a more general mathematical analysis. The present collision problem also requires integration over the impact-parameter magnitude. Its inclusion makes the problem higher-dimensional and hence more demanding, but also opens new possibilities for how the averaging can be performed, as illustrated later in the text.

In this work, we carry out a systematic study of how the water molecule's excitation probabilities depend on the proton-path parameters and examine several numerical techniques for performing the necessary averaging and impact-parameter integration to arrive at the orientation-averaged excitation cross sections. We compare these approaches in terms of the accuracy achieved at a given computational cost. Based on these numerical experiments, we recommend the most efficient scheme for a specified target accuracy. While we adopt a relatively simple model of the molecular excitation probabilities, we expect the main results concerning the efficiency of the averaging to carry over to more advanced methods we plan to apply in the future. Additionally, we focus on cross sections for excitation to bound singlet electronic states of water which are key inputs to track-structure models yet are difficult to measure directly, while also being the most feasible target for near-term follow-up work.

\section{Theory}
\label{sec:theory}

\subsection{Impact parameter method and path parametrization}
\label{sec:impact}

We consider the semiclassical impact-parameter method, in which the electrons of the target molecule (water in our case) are treated quantum-mechanically while the projectile (proton) is modeled by a moving Coulomb potential following a predefined trajectory $\mathbf{R}(t)$. Moreover, we adopt the straight-line approximation and parametrize the trajectory as $\mathbf{R}(t)=\mathbf{s}_0+\mathbf{v}t$, where $\mathbf{v}$ is the velocity of the proton and $\mathbf{s}_0$ is the point of closest approach to the origin of the coordinate system, i.e., at $t=0$. As a result, we have the orthogonality relationship $\mathbf{s}_0\cdot \mathbf{v} = 0$. The target water molecule is placed within the $yz$ plane with the center of mass located at the origin of the coordinate system. The $z$ axis coincides with the $C_2$ symmetry axis of the molecule. The geometry of the water molecule in XYZ format is provided in the supplementary information.

\begin{figure}[t!]
\centering
\includegraphics[width=0.9\textwidth]{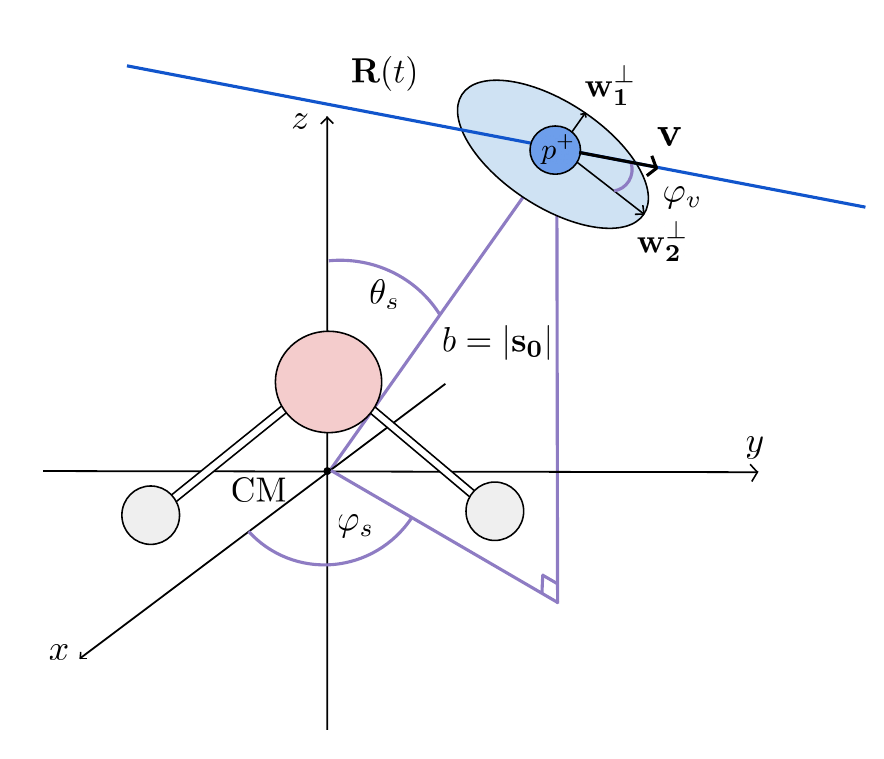}
\caption{\label{fig:system} Illustration of the variables that parametrize the proton trajectory.}
\end{figure}

To parametrize the proton trajectory $\mathbf{R}(t)$, we introduce five variables. The first is the impact parameter defined as $b=|\mathbf{s}_0|$ and the second is the speed of the proton, $v=|\mathbf{v}|$. The latter is treated as a fixed parameter and the averaging is never performed over it. Most calculations reported in this work were performed separately for $v=6.3\,$a.u. (proton energy $\approx 1\,$MeV) and $v=1\,$a.u. (proton energy $\approx 25\,$keV). Next, we introduce the polar and azimuthal angles $\theta_s\in[0,\pi]$ and $\varphi_s\in[0,2\pi)$, such that $\mathbf{s}_0 = b\left[\sin\theta_s\cos\varphi_s,\;\sin\theta_s\sin\varphi_s,\;\cos\theta_s\right]$.
Finally, the angle $\varphi_v\in[0,2\pi)$ specifies the direction of the proton velocity within the plane perpendicular to $\mathbf{s}_0$. More precisely, let $\mathbf{w}_1^\perp$ and $\mathbf{w}_2^\perp$ be two orthonormal vectors that lie within this plane, defined as:
\begin{align}
\begin{split}
    &\mathbf{w}_1^\perp = \frac{\hat{\mathbf{s}} \times \hat{\mathbf{u}}}{\|\hat{\mathbf{s}} \times \hat{\mathbf{u}}\|}, \\
    &\mathbf{w}_2^\perp = \hat{\mathbf{s}} \times \mathbf{w}_1^\perp,
\end{split}
\end{align}
where $\hat{\mathbf{s}} = \frac{\mathbf{s}_0}{b}$, and $\hat{\mathbf{u}} = \hat{\mathbf{z}}$ when $|\hat{\mathbf{s}} \cdot \hat{\mathbf{z}}| < 0.99$ and $\hat{\mathbf{u}} = \hat{\mathbf{x}}$ otherwise to prevent near-zero cross product. Then we have:
\begin{align}
    \mathbf{v} = v \left( \mathbf{w}_1^\perp \cos\varphi_v + \mathbf{w}_2^\perp \sin\varphi_v \right).
\end{align}
Note that $\mathbf{w}_1^\perp$ and $\mathbf{w}_2^\perp$ form an orthonormal pair by construction and are orthogonal to $\mathbf{s}_0$. The definition of all variables is illustrated in Fig.~\ref{fig:system}, see also Ref.~\cite{kruk2025signatures}. It is important to point out that the angles $(\varphi_s,\theta_s,\varphi_v)$ (in the order they are written) correspond to the intrinsic $ZY'Z''$ Euler angles~\cite{zare1988angular} with the last angle $\varphi_v$ shifted by $+\frac{\pi}{2}$. These angles rotate the reference trajectory with $\mathbf{s}_0 = b\hat{\mathbf{z}}$ and $\mathbf{v} = v\hat{\mathbf{x}}$ into the general collision geometry while keeping the water molecule fixed. 

Assume that we have a model that generates the probabilities $p_{0\rightarrow f}$ for proton-induced excitation of the target molecule from the initial ground electronic state to some final electronic state $f$. The rotational and vibrational degrees of freedom are not taken into account. In this work, we focus on electronically bound singlet excited states, i.e., final states $f$ whose vertical excitation energy lies below the first vertical ionization energy of water calculated within the same electronic-structure model. Focusing on state-resolved bound electronic excitation provides a particularly stringent test for trajectory-averaging schemes. Unlike total ionization or total electron-capture cross sections, where summing over all occupied orbitals and final states tends to smooth out orientational variations, state-resolved excitation probabilities obey strict $C_{2v}$ reflection-symmetry selection rules, include dipole-forbidden states with higher-multipole angular structure, and span a broad range of impact parameters from close collisions to long-range dipole tails. Consequently, quadrature schemes that converge reliably for individual bound excited states are expected to perform at least as well for summed inelastic channels.

The excitation probabilities $p_{0\rightarrow f}$ strongly depend on the orientation of the path with respect to the molecule and hence it is appropriate to write them as $p_{0\rightarrow f}(b,v,\varphi_s,\theta_s,\varphi_v)$, exposing the dependence on the parameters defined above. When the proton travels through an isotropic medium, it encounters randomly oriented molecules; hence, the angular average alone can be written as:
\begin{align}
    \bar{p}_{0\rightarrow f}(b,v) = \frac{1}{8\pi^2}
    \int_0^{2\pi} d\varphi_s \int_0^{\pi} d\theta_s\,\sin\theta_s \int_0^{2\pi} d\varphi_v\;
    p_{0\rightarrow f}(b,v,\varphi_s,\theta_s,\varphi_v),
\end{align}
where the factor of $8\pi^2$ comes from the normalization condition. Next, per unit of distance traveled, the proton encounters a number of water molecules proportional to $2\pi b\,db$ with an impact parameter within the interval $[b,b+db]$. Therefore, the cross section for the excitation induced by a proton with speed $v$ is usually defined as:
\begin{align}
    \sigma_{0\rightarrow f}(v) = 2\pi \int_0^\infty db\;b\,\bar{p}_{0\rightarrow f}(b,v).
\end{align}
Inserting the angle-averaged probability and simplifying, one can write the cross section in explicit form:
\begin{align}
\label{eq:sigmaav}
    \sigma_{0\rightarrow f}(v) = \frac{1}{4\pi}\int_0^\infty db\;b\,
    \int_0^{2\pi} d\varphi_s \int_0^{\pi} d\theta_s\,\sin\theta_s \int_0^{2\pi} d\varphi_v\;
    p_{0\rightarrow f}(b,v,\varphi_s,\theta_s,\varphi_v).
\end{align}
Together with the density of the medium, $\sigma_{0\rightarrow f}(v)$ determines the number of water molecules excited per unit path length as well as the mean free path between consecutive excitation events.

\subsection{Excitation probability model}
\label{sec:model}

To determine the excitation probability for a given proton trajectory, we adopt a model based on first-order time-dependent perturbation theory (the impact-parameter equivalent of the first Born approximation~\cite{frame1931mathematical,bates2012atomic,mcdowell1970introduction}). In this section, we describe this model and provide the essential technical details of the calculations.

The total Hamiltonian of the system is written as $H(t)=H_0 + V(t)$, where $H_0$ is the electronic Hamiltonian of the isolated molecule and $V(t)=-\sum_n \frac{1}{\vert{}\mathbf{r}_n - \mathbf{R}(t)\vert{}}$ is the Coulomb interaction between the moving proton and all electrons of the molecule, with $\mathbf{r}_n$ denoting the position of the $n$th electron. The nuclei of the target molecule are assumed to be stationary, so their interaction with the projectile enters only as a purely time-dependent scalar term that does not contribute to the excitation probability.

It is convenient to define the following time-dependent quantity:
\begin{align}
    T_{0\rightarrow f}(t;b,v,\varphi_s,\theta_s,\varphi_v) = \langle \Psi_f | V(t) | \Psi_0 \rangle,
\end{align}
where $\Psi_0$ is the electronic ground-state wavefunction and $\Psi_f$ is the wavefunction of an electronically bound excited state. Both are eigenfunctions of the unperturbed Hamiltonian $H_0$ with energies $E_0$ and $E_f$, respectively. It is also convenient to define the excitation energy through the formula $\omega_f = E_f - E_0 > 0$. The total transition amplitude for the excitation $0\rightarrow f$ is given by the integral (up to an irrelevant phase factor):
\begin{align}
\label{eq:transm}
    M_{0\rightarrow f}(b,v,\varphi_s,\theta_s,\varphi_v) = 
    \int_{-\infty}^{+\infty} dt\;e^{i\omega_f t}\,
    T_{0\rightarrow f}(t;b,v,\varphi_s,\theta_s,\varphi_v),
\end{align}
and the excitation probability introduced in the previous section is found using the standard formula:
\begin{align}
\label{eq:prob}
    p_{0\rightarrow f}(b,v,\varphi_s,\theta_s,\varphi_v) = 
    |M_{0\rightarrow f}(b,v,\varphi_s,\theta_s,\varphi_v)|^2.
\end{align}
In practice, the integral in $M_{0\rightarrow f}$ is split into two independent halves: the right $(0,+T_R]$ and the left $[-T_L , 0]$. Within each half, the integral is computed numerically using the trapezoidal rule with a step size $h=0.01\,$a.u., whilst the asymptotic parts of the integral from $T_R$ to $+\infty$ and from $-\infty$ to $-T_L$ are calculated analytically using a multipole expansion (see below). The algorithm adaptively extends the integration interval in time blocks of $T = 10$. At the end of each block, the relative error of the transition probability is checked for convergence to the threshold of 0.1\%. To avoid spurious convergence due to the integrand accidentally crossing zero, the convergence condition must be achieved in 3 subsequent blocks in a row. The right and left halves are checked for convergence independently. We verified that further reduction of the integration step size $h$ does not lead to significant changes in the final results. We also tested more advanced quadrature schemes, such as the Filon method~\cite{filon1930iii,iserles2005efficient}, that take into account the oscillatory nature of the factor $e^{i\omega_f t}$ present in the integrand. However, because the excitation energies $\omega_f$ considered here are moderate, this did not yield an appreciable improvement in accuracy.

When the projectile is far enough from the molecule, the multipole expansion of $V(t)$ is sufficiently accurate for our purposes. We truncate this expansion at the dipole term (the lowest-order term that contributes to $T_{0\rightarrow f}$):
\begin{align}
    V(t) = -\sum_n \frac{1}{|\mathbf{r}_n - \mathbf{R}(t)|} \approx 
    -\sum_n \left[ \frac{1}{|\mathbf{R}(t)|} + 
    \frac{\mathbf{r}_n\cdot \mathbf{R}(t)}{|\mathbf{R}(t)|^3}\right] = 
    -\frac{N}{|\mathbf{R}(t)|} + \frac{\mathbf{d}\cdot \mathbf{R}(t)}{|\mathbf{R}(t)|^3},
\end{align}
where $N$ is the total number of electrons in the system and $\mathbf{d}=-\sum_n \mathbf{r}_n$ is the total electronic dipole operator. Note that the first term in this expansion (the monopole term) does not contribute to the off-diagonal transition amplitude $T_{0\rightarrow f}$ due to the orthogonality between the electronic states and can be neglected.

To determine the excited-state energies, one-particle transition densities, and electronic transition dipole moments, we use the second-order algebraic diagrammatic construction [ADC(2)] method~\cite{schirmer1982beyond,trofimov1995efficient,dreuw2015algebraic}. We follow Refs.~\cite{schirmer2004intermediate,mester2018reduced} for the details of the implementation of all necessary quantities. The cc-pVDZ basis set~\cite{dunning1989gaussian} is used for all atoms of the target molecule. We found that further extension of the basis set has minor effect on the conclusions regarding the performance of various quadrature schemes used for the trajectory averaging. Examples of such tests in larger basis sets, including diffuse-augmented basis sets, are given further in the text.

An important issue to address here is the fact that the first Born approximation is quantitatively reliable at high projectile speeds, but is well known to become inaccurate at lower velocities, where strong-coupling effects and electron capture become significant and first-order perturbation theory can violate unitarity~\cite{inokuti1971inelastic}. However, the primary objective of this work is not to provide quantitative low-energy cross sections, but rather to investigate the orientational dependence of the excitation probabilities and to benchmark numerical quadrature schemes for trajectory averaging. The angular structure of the integrand is governed primarily by the molecular symmetry, the spatial shape of the electronic transition densities, and the straight-line impact-parameter geometry. All of these features are shared by more advanced non-perturbative impact-parameter methods such as real-time time-dependent density functional theory or close-coupling approaches. Therefore, the first Born approximation serves as a computationally efficient testbed whose quadrature convergence properties are expected to transfer largely to higher-level models, even in velocity regimes where the absolute cross sections are not quantitatively accurate.

\section{Numerical averaging methods}

\subsection{Reference data}
\label{sec:ref}

In order to unambiguously compare different numerical schemes for averaging over trajectories, a reliable set of reference data is required. To this end, we used a simple numerical approach whose accuracy can be systematically improved without conceptual or technical difficulties.

After considerable experimentation, we settled upon the Gauss-Chebyshev quadrature of the second kind for integration over the impact parameter. This quadrature evaluates the following integrals:
\begin{align}
    \int_{-1}^{+1} dx\;\sqrt{1-x^2} f(x) \approx \sum_{i=1}^n w_i\,f(x_i),
\end{align}
where $x_i=\cos\big(\frac{i\pi}{n+1}\big)$ and $w_i=\frac{\pi}{n+1}\sin^2\big(\frac{i \pi}{n+1}\big)$ are the grid nodes and weights, respectively. The continuous change of variables $b=\frac{1+x}{1-x}$ (equivalently $x=\frac{b-1}{b+1}$) is used to map the integration interval $[-1,+1]$ onto $[0,\infty)$, with the corresponding Jacobian and the factor $(1-x^2)^{-1/2}$ absorbed into $f(x)$. We also tested several other quadrature schemes for the impact-parameter integration, both directly over the semi-infinite interval $[0,\infty)$ (e.g., Gauss-Laguerre quadrature) and over a finite interval after a suitable change of variables (e.g., trapezoidal or Gauss-Legendre quadratures). We also tested an approach in which truncation of the integration interval to a finite domain $[0,b_\mathrm{max}]$ is performed first. This idea is motivated by the known large-$b$ asymptotics~\cite{Seaton1962,Stauffer1965,Alder1956,Fano1963,Sigmund2006} of the integrand, which suggest a cutoff of roughly $b_\mathrm{max}=v/\omega_f$ for dipole-allowed states (with generalizations to other states also possible). Unfortunately, this makes the quadrature both state- and velocity-dependent. Even after accepting that, we found that the $b_\mathrm{max}$ parameter is hard to set universally in practice. The optimal values of $b_\mathrm{max}$ deviated significantly from the above estimate and required the introduction of arbitrary offsets. Using a semi-infinite quadrature (or an appropriate change of variables) avoids this problem and leaves the grid size as the only parameter. Overall, we found the Gauss-Chebyshev quadrature to be nearly optimal in a molecular setting, which is probably also a reflection of its popularity in numerical grids used in density functional theory~\cite{becke1988multicenter,treutler1995efficient}. For this reason, we also used this quadrature in all remaining numerical schemes tested in this work.

To generate the reference results, we used a simple trapezoidal rule for integration over the three angles $(\varphi_s,\theta_s,\varphi_v)$. In the case of the polar angle $\theta_s$, one can also perform the change of variables $u=\cos\theta_s$ to eliminate the $\sin\theta_s$ factor in the volume element, at the cost of making the integrand potentially less regular near the endpoints. After initial tests, we found that neither scheme (without or with the change of variables) has a clear advantage in our particular case and hence the reference results were generated using the former approach. To summarize, the reference data were generated using the trapezoidal rule on equidistant grids for all three angles, combined with Gauss-Chebyshev quadrature of the second kind for the impact parameter. Note that in the integration over the two variables with the domain in $[0,2\pi)$ we always include the end points $0$ and $2\pi$ as separate nodes when defining the total number of points in the quadrature. However, the points $0$ and $2\pi$ lead to identical trajectories that do not have to be calculated separately. While this is merely a convention, it has to be taken into account to avoid double-counting when the total number of trajectories is determined for a given quadrature.

Regarding the range of excited states considered, we initially performed calculations for a large number of states and ultimately generated a complete set of results for the five lowest-energy singlet excited states. However, after analyzing these data, we found it sufficient to restrict most of the subsequent discussion to the first two excited states. This choice is not based on their ordering in terms of energy, but rather on the performance of quadrature schemes used for the averaging procedures. We found that the results for the first excited state are the most representative, systematically exhibiting typical median error behavior across all averaging procedures and states considered. For the second excited state, on the other hand, the results are consistently the worst for all averaging methods. This is most likely related to the fact that the symmetry of this state (irreducible representation A$_2$ of the C$_{2v}$ point group) makes the dipole transitions from the ground electronic states forbidden. As a result, the proton-induced transition probabilities for this state vanish significantly faster~\cite{Seaton1962,Stauffer1965,Alder1956,Fano1963,Sigmund2006} as a function of $b$ than for dipole-allowed states; moreover, the angular dependence of the integrand is more spatially compact and starts at a higher-order multipole when expanded in terms of spherical harmonics. In the remainder of the text, most results are given only for the first (B$_1$) and the second (A$_2$) excited states; the results for the former should be treated as the median behavior in term of accuracy, while the latter as the worst-case scenario. However, at the end of the text we provide final comparisons that include a larger number of states than the first two for a more complete picture.

To generate reliable reference results, we systematically increased the size of the Chebyshev grid (denoted by $R$) in steps of five and the size of the equidistant angular grid (denoted by $N$) in steps of three, repeating the cross-section calculations for all combinations of these parameters with the total grid size $R\cdot N\cdot ( N -1)^2$. We found that the results obtained for $R=20$ and $N=21$ are well converged with respect to the grid size, with a remaining relative uncertainty estimated to be at most a few tenths of a percent, which is negligible for our target accuracy thresholds. To illustrate this, we introduce the relative errors with respect to the reference cross sections through the formula:
\begin{align}
\label{eq:re}
    \mbox{RE}\% = \frac{\sigma_{0\rightarrow f}^{RN}(v)-\sigma_{0\rightarrow f}^{\mbox{\scriptsize ref}}(v)}{\sigma_{0\rightarrow f}^{\mbox{\scriptsize ref}}(v)}\cdot 100\%,
\end{align}
where $\sigma_{0\rightarrow f}^{\mbox{\scriptsize ref}}(v)$ denotes the reference results obtained with $R=20$ and $N=21$, while $\sigma_{0\rightarrow f}^{RN}(v)$ is the corresponding cross section obtained for a given combination of the parameters $R$ and $N$. An analogous error metric is used for the other quadrature schemes considered in this work.
\begin{table}[h!]
\caption{Relative errors, see Eq.~\eqref{eq:re}, of the Chebyshev+trapezoidal quadrature with $R$ radial and $N$ angular points with respect to the $R=20$ and $N=21$ reference (speed of the proton: $v=1\,$a.u.).}
\label{tab:refv1}
\begin{tabular}{crrrr}
\toprule
$N\backslash R$ & \multicolumn{1}{c}{5}  & \multicolumn{1}{c}{10} 
      & \multicolumn{1}{c}{15} & \multicolumn{1}{c}{20} \\
\midrule
\multicolumn{5}{c}{state 1 (B$_1$)} \\
\midrule
3 & 36.1\% & 8.6\% & 9.5\% & 9.5\% \\
6 & 13.5\% & $-$2.6\% & $-$2.1\% & $-$2.1\% \\
9 & 14.7\% & $-$1.4\% & $-$0.8\% & $-$0.8\% \\
12 & 15.2\% & $-$0.9\% & $-$0.3\% & $-$0.3\% \\
15 & 15.4\% & $-$0.7\% & $-$0.2\% & $-$0.2\% \\
18 & 15.5\% & $-$0.6\% & $-$0.1\% & $-$0.1\% \\
21 & 15.5\% & $-$0.6\% & $-$0.0\% & \multicolumn{1}{c}{--} \\
\midrule
\multicolumn{5}{c}{state 2 (A$_2$)} \\
\midrule
3 & 20.6\% & $-$6.2\% & $-$6.0\% & $-$6.0\% \\
6 & 31.8\% & $-$3.6\% & $-$1.4\% & $-$1.5\% \\
9 & 31.9\% & $-$2.9\% & $-$0.8\% & $-$0.8\% \\
12 & 32.8\% & $-$2.4\% & $-$0.1\% & $-$0.2\% \\ 
15 & 32.9\% & $-$2.3\% & 0.0\% & $-$0.1\% \\
18 & 33.0\% & $-$2.2\% & 0.1\% & 0.0\% \\
21 & 33.0\% & $-$2.2\% & 0.1\% & \multicolumn{1}{c}{--} \\
\botrule
\end{tabular}
\end{table}

\begin{table}[h!]
\caption{Same as Table~\ref{tab:refv1}, but for a proton speed of $v=6.3\,$a.u.}
\label{tab:refv6}
\begin{tabular}{crrrr}
\toprule
$N\backslash R$ & \multicolumn{1}{c}{5}  & \multicolumn{1}{c}{10} 
      & \multicolumn{1}{c}{15} & \multicolumn{1}{c}{20} \\
\midrule
\multicolumn{5}{c}{state 1 (B$_1$)} \\
\midrule
3 & 110.4\% & 78.1\% & 82.6\% & 82.2\% \\
6 & 15.7\% & $-$3.3\% & $-$0.5\% & $-$0.7\% \\
9 & 16.3\% & $-$2.9\% & 0.0\% & $-$0.2\% \\
12 & 16.5\% & $-$2.7\% & 0.2\% & 0.0\% \\
15 & 16.6\% & $-$2.7\% & 0.3\% & 0.0\% \\
18 & 16.7\% & $-$2.6\% & 0.3\% & 0.1\% \\ 
21 & 16.7\% & $-$2.6\% & 0.3\% & \multicolumn{1}{c}{--} \\
\midrule
\multicolumn{5}{c}{state 2 (A$_2$)} \\
\midrule
3 & $-$81.8\% & $-$84.3\% & $-$84.0\% & $-$84.1\% \\
6 & 14.6\% & $-$5.9\% & $-$3.5\% & $-$3.6\% \\
9 & 16.1\% & $-$4.0\% & $-$1.6\% & $-$1.8\% \\
12 & 17.5\% & $-$2.9\% & $-$0.5\% & $-$0.6\% \\
15 & 17.7\% & $-$2.6\% & $-$0.2\% & $-$0.3\% \\
18 & 17.9\% & $-$2.5\% & $-$0.1\% & $-$0.2\% \\
21 & 17.9\% & $-$2.4\% & 0.0\% & \multicolumn{1}{c}{--} \\
\botrule
\end{tabular}
\end{table}

In Tables~\ref{tab:refv1} and \ref{tab:refv6}, we report the convergence of the reference calculations for proton speeds of $v=1\,$a.u. and $v=6.3\,$a.u., respectively. It is clear that by the time the reference grid settings ($R=20$ and $N=21$) are reached, the results are converged to within $0.1-0.3\%$. Therefore, we can confidently use this data for assessing the accuracy of other methods introduced further in the text. Because the number of trajectories required for $R=20$ and $N=21$ is on the order of $2 \times 10^5$, this grid is not practical beyond providing reference data. Nonetheless, one can consider whether a smaller grid size yields accuracy levels required in practice. However, even for a relative accuracy target of 10\%, Tables~\ref{tab:refv1} and \ref{tab:refv6} show that achieving this threshold uniformly across all states and proton speeds requires $R=10$ and $N=6$, corresponding to over a thousand unique trajectories (and several thousand for the 5\% target). This number is still quite large and, as we will see shortly, is not competitive with the more advanced quadrature schemes introduced in the following sections.

In assessing the numerical results reported below, we adopt three distinct relative error targets, namely 10\%, 5\%, and 1\%, and seek quadrature schemes that consistently meet them across different excited states and proton speeds with a minimal number of trajectory evaluations. The reasons for adopting these particular targets are purely pragmatic. A relative error of 10\% is acceptable when combined with qualitative or semi-quantitative theoretical models, or when comparing against experimental cross sections that often carry comparable uncertainties. A 5\% error is generally sufficient for most production studies, as the errors introduced by the underlying electronic-structure models and other approximations in the impact-parameter approach are expected to be of comparable or larger magnitude. Finally, the 1\% target is reserved primarily for benchmark studies or high-fidelity comparisons between different theoretical models.

\subsection{Scheme 1: Simpson method}

The first numerical averaging scheme tested in this work (Scheme 1) employs the same product grid as the reference method described in the previous section. However, while the integration over the impact parameter $b$ is unchanged, the angular integrations are carried out using composite Simpson's rule; for even numbers of grid points ($N=6, 12, 18$), the remaining final subinterval is integrated using Blake's modified Simpson formula~\cite{Blake1971} based on a quadratic fit to the last three points. As this method relies on a piecewise quadratic approximation of the integrand, one might expect it to outperform the trapezoidal rule for sufficiently smooth integrands.

\begin{table}[h!]
\caption{Relative errors, see Eq.~\eqref{eq:re}, of the Chebyshev+Simpson quadrature (Scheme 1) with $R$ radial and $N$ angular points with respect to the reference (speed of the proton: $v=1\,$a.u.).}
\label{tab:simpsonv1}
\begin{tabular}{crrrr}
\toprule
$N\backslash R$ & \multicolumn{1}{c}{5}  & \multicolumn{1}{c}{10} 
      & \multicolumn{1}{c}{15} & \multicolumn{1}{c}{20} \\
\midrule
\multicolumn{5}{c}{state 1 (B$_1$)} \\
\midrule
3 & 81.5\% & 44.8\% & 45.9\% & 45.9\% \\
6 & 10.9\% & $-$4.8\% & $-$4.1\% & $-$4.1\% \\
9 & 17.8\% & 0.8\% & 1.4\% & 1.4\% \\ 
12 & 15.6\% & $-$0.5\% & 0.1\% & 0.1\% \\
15 & 15.7\% & $-$0.4\% & 0.1\% & 0.1\% \\ 
18 & 15.7\% & $-$0.4\% & 0.1\% & 0.1\% \\ 
21 & 15.7\% & $-$0.4\% & 0.1\% & 0.1\% \\
\midrule
\multicolumn{5}{c}{state 2 (A$_2$)} \\
\midrule
3 & 60.8\% & 25.1\% & 25.3\% & 25.3\% \\
6 & 43.1\% & 2.5\% & 5.0\% & 4.9\% \\
9 & 47.7\% & 5.8\% & 8.7\% & 8.6\% \\
12 & 34.8\% & $-$1.1\% & 1.3\% & 1.2\% \\
15 & 33.1\% & $-$2.0\% & 0.2\% & 0.1\% \\ 
18 & 33.4\% & $-$1.7\% & 0.4\% & 0.3\% \\ 
21 & 33.0\% & $-$2.0\% & 0.2\% & 0.1\% \\
\botrule
\end{tabular}
\end{table}

\begin{table}[h!]
\caption{Same as Table~\ref{tab:simpsonv1}, but for a proton speed of $v=6.3\,$a.u.}
\label{tab:simpsonv6}
\begin{tabular}{crrrr}
\toprule
$N\backslash R$ & \multicolumn{1}{c}{5}  & \multicolumn{1}{c}{10} 
      & \multicolumn{1}{c}{15} & \multicolumn{1}{c}{20} \\
\midrule
\multicolumn{5}{c}{state 1 (B$_1$)} \\
\midrule
3 & 180.2\% & 137.2\% & 143.3\% & 142.6\% \\
6 & 7.7\% & $-$10.3\% & $-$7.6\% & $-$7.8\% \\
9 & 17.8\% & $-$1.8\% & 1.1\% & 0.9\% \\
12 & 16.2\% & $-$3.0\% & $-$0.1\% & $-$0.3\% \\
15 & 16.6\% & $-$2.6\% & 0.3\% & 0.1\% \\
18 & 16.6\% & $-$2.7\% & 0.2\% & 0.0\% \\
21 & 16.6\% & $-$2.6\% & 0.3\% & 0.1\% \\
\midrule
\multicolumn{5}{c}{state 2 (A$_2$)} \\
\midrule
3 & $-$75.7\% & $-$79.1\% & $-$78.6\% & $-$78.7\% \\
6 & 26.8\% & 0.4\% & 3.2\% & 3.0\% \\
9 & 40.6\% & 14.0\% & 17.2\% & 17.0\% \\
12 & 21.3\% & 0.2\% & 2.8\% & 2.6\% \\
15 & 18.3\% & $-$2.1\% & 0.4\% & 0.2\% \\
18 & 18.8\% & $-$1.7\% & 0.8\% & 0.7\% \\
21 & 18.2\% & $-$2.1\% & 0.3\% & 0.2\% \\
\botrule
\end{tabular}
\end{table}

In Tables~\ref{tab:simpsonv1} and \ref{tab:simpsonv6}, we report the relative errors (with respect to the reference data) of the Chebyshev+Simpson quadrature (Scheme 1) using $R$ nodes for the impact parameter $b$ and $N$ equidistant points in each angular degree of freedom. The results obtained with this method are unsatisfactory. First, while the accuracy on larger odd angular grids ($N \ge 15$, as well as $N \ge 12$ for state 1 at $v=1\,$a.u.) is comparable to or slightly better than that of the trapezoidal rule, the results for smaller grids ($N \le 9$) and for even grids on state 2 ($N=12, 18$) show little improvement or deteriorate substantially. Second, the convergence with respect to $N$ is non-monotonic. For example, in numerous cases the results obtained with $N=6$ yield smaller relative errors than those obtained with $N=9$; similarly, for the second excited state at larger $N$, the even grids ($N=12, 18$) exhibit noticeably larger errors than the neighbouring odd grids ($N=15, 21$). The reversal between $N=6$ and $N=9$ is particularly striking for the second excited state at the higher proton speed. This non-monotonic behavior does not reflect any general advantage of $N=6$. Instead, it arises from the interaction between the periodic angular harmonics of the integrand and Simpson's alternating weights, most notably the aliasing of the fourth angular harmonic at odd $N=9$ for the dipole-forbidden A$_2$ state. For even $N$, this effect is compounded by the asymmetric end-panel correction required by Blake's formula. Because such error behavior depends sensitively on the harmonic structure of the integrand and is unlikely to transfer reliably across states or systems, using coarse grids such as $N=6$ without an external reference is risky. 

Overall, this modified Simpson quadrature offers a competitive edge over the simpler trapezoidal rule only on larger odd grids when aiming at high ($\approx 1\%$) accuracy, and even in this regime the improvement is modest. For this reason, it makes little sense to test higher-order Newton-Cotes quadratures based on the same uniform product grid in all angular degrees of freedom. This prompted us to consider alternative schemes with genuinely different distributions of points.

\subsection{Scheme 2: Lebedev-Laikov method}

For integration over the solid angle, Lebedev-Laikov quadrature~\cite{lebedev1975values,lebedev1976quadratures,lebedev1999quadrature} is a powerful alternative to a uniform product grid and is widely used in modern quantum chemistry, see for example Refs.~\cite{becke1988multicenter,treutler1995efficient,Blech2024}. In our second averaging approach (Scheme 2), we apply this quadrature to integrate over the angles $(\varphi_s,\theta_s)$. By temporarily dropping the subscripts from both variables, this can be written as:
\begin{align}
    \int_0^{\pi} d\theta\,\sin\theta \int_0^{2\pi} d\varphi\;f(\theta,\varphi) 
    \approx \sum_k w_k\,f(\theta_k,\varphi_k),
\end{align}
where the quadrature nodes $(\theta_k,\varphi_k)$ and weights $w_k$ are tabulated and were taken from the literature~\cite{lebedev1975values,lebedev1976quadratures,lebedev1999quadrature}. Note that in the original papers, the weights are usually normalized according to $\sum_k w_k = 4\pi$, so they have to be properly rescaled to make the above equation valid.

The Lebedev-Laikov quadrature was designed to integrate all spherical harmonics up to a given degree $L$ exactly. In this work, we use the canonical grids with $N_{\mathrm{LL}}=6$, 14, 26, and 38 points, which integrate spherical harmonics exactly up to degree $L=3$, 5, 7, and 9, respectively. Additionally, we test an 18-point quadrature outside the canonical sequence, obtained by combining the 6 vertices and 12 edge midpoints of a regular octahedron and radially projecting them onto the unit sphere~\cite{mclaren1963optimal}. While formally exact only up to $L=5$, the same as the 14-point quadrature, it can be more accurate than its formal order suggests and is therefore worth examining as a potential low-cost alternative to higher-order grids. However, when analyzing convergence systematically, only the canonical sequence ($N_{\mathrm{LL}}=6, 14, 26, 38$) should be considered, as the 18-point quadrature does not belong to the same hierarchy. Based on our previous experience, integration over the remaining angular variable $\varphi_v$ is performed using the trapezoidal rule on an equidistant grid of $N_v$ points, while Gauss-Chebyshev quadrature of the second kind with $R$ points is retained for the impact parameter. Note that Scheme 2 has the drawback of introducing three independent grid parameters ($R$, $N_{\mathrm{LL}}$, and $N_v$) to control.

\begin{table}[h!]
\caption{Relative errors, see Eq.~\eqref{eq:re}, with respect to the reference of Scheme 2 with $R$ radial points, $N_{\mathrm{LL}}$ points of the Lebedev-Laikov quadrature, and $N_v$ equidistant points for integration over $\varphi_v$ (speed of the proton: $v=1\,$a.u.).}
\tiny
\label{tab:scheme2v1}
\begin{tabular}{crrrrr|crrrrr}
\toprule
\multicolumn{6}{c|}{state 1 (B$_1$)} & \multicolumn{6}{c}{state 2 (A$_2$)} \\
\midrule
\multicolumn{6}{c|}{$R=5$} & \multicolumn{6}{c}{$R=5$} \\
\midrule
$N_{\mathrm{LL}}\backslash N_v$ & 
\multicolumn{1}{c}{3} & 
\multicolumn{1}{c}{5} & 
\multicolumn{1}{c}{6} & 
\multicolumn{1}{c}{7} & 
\multicolumn{1}{c|}{9} &
$N_{\mathrm{LL}}\backslash N_v$ & 
\multicolumn{1}{c}{3} & 
\multicolumn{1}{c}{5} & 
\multicolumn{1}{c}{6} & 
\multicolumn{1}{c}{7} & 
\multicolumn{1}{c}{9} \\
\midrule
6 & 6.3\% & 0.2\% & 4.9\% & 4.6\% & 4.8\% & 6 & 10.5\% & $-$44.7\% & $-$16.1\% & $-$15.7\% & $-$16.2\% \\
14 & 27.7\% & 15.8\% & 16.2\% & 16.1\% & 16.2\% & 14 & 25.5\% & 38.7\% & 44.0\% & 41.2\% & 44.0\% \\
18 & 32.4\% & 11.9\% & 15.1\% & 15.1\% & 15.1\% & 18 & 44.3\% & 15.8\% & 24.1\% & 25.2\% & 24.0\% \\
26 & 30.4\% & 13.6\% & 15.6\% & 15.6\% & 15.6\% & 26 & 36.3\% & 25.6\% & 32.6\% & 32.1\% & 32.6\% \\
38 & 35.1\% & 13.7\% & 15.7\% & 15.7\% & 15.6\% & 38 & 36.2\% & 26.5\% & 32.8\% & 32.2\% & 32.8\% \\
\midrule
\multicolumn{6}{c|}{$R=10$} & \multicolumn{6}{c}{$R=10$} \\
\midrule
$N_{\mathrm{LL}}\backslash N_v$ & 
\multicolumn{1}{c}{3} & 
\multicolumn{1}{c}{5} & 
\multicolumn{1}{c}{6} & 
\multicolumn{1}{c}{7} & 
\multicolumn{1}{c|}{9} &
$N_{\mathrm{LL}}\backslash N_v$ & 
\multicolumn{1}{c}{3} & 
\multicolumn{1}{c}{5} & 
\multicolumn{1}{c}{6} & 
\multicolumn{1}{c}{7} & 
\multicolumn{1}{c}{9} \\
\midrule
6 & $-$6.9\% & $-$12.0\% & $-$7.4\% & $-$7.6\% & $-$7.4\% & 6 & $-$16.8\% & $-$58.4\% & $-$27.4\% & $-$27.2\% & $-$27.6\% \\
14 & 11.4\% & $-$0.6\% & $-$0.2\% & $-$0.3\% & $-$0.2\% & 14 & $-$8.6\% & $-$1.0\% & 4.9\% & 1.9\% & 4.8\% \\
18 & 15.8\% & $-$3.9\% & $-$0.7\% & $-$0.7\% & $-$0.7\% & 18 & 8.8\% & $-$15.9\% & $-$7.6\% & $-$6.3\% & $-$7.7\% \\
26 & 13.9\% & $-$2.5\% & $-$0.5\% & $-$0.5\% & $-$0.5\% & 26 & 1.3\% & $-$9.5\% & $-$2.2\% & $-$2.7\% & $-$2.3\% \\
38 & 18.6\% & $-$2.4\% & $-$0.4\% & $-$0.4\% & $-$0.5\% & 38 & 1.4\% & $-$9.0\% & $-$2.1\% & $-$2.8\% & $-$2.2\% \\
\midrule
\multicolumn{6}{c|}{$R=15$} & \multicolumn{6}{c}{$R=15$} \\
\midrule
$N_{\mathrm{LL}}\backslash N_v$ & 
\multicolumn{1}{c}{3} & 
\multicolumn{1}{c}{5} & 
\multicolumn{1}{c}{6} & 
\multicolumn{1}{c}{7} & 
\multicolumn{1}{c|}{9} &
$N_{\mathrm{LL}}\backslash N_v$ & 
\multicolumn{1}{c}{3} & 
\multicolumn{1}{c}{5} & 
\multicolumn{1}{c}{6} & 
\multicolumn{1}{c}{7} & 
\multicolumn{1}{c}{9} \\
\midrule
6 & $-$6.4\% & $-$11.5\% & $-$6.9\% & $-$7.2\% & $-$7.0\% & 6 & $-$16.4\% & $-$58.2\% & $-$27.4\% & $-$27.3\% & $-$27.6\% \\
14 & 12.0\% & 0.0\% & 0.4\% & 0.3\% & 0.4\% & 14 & $-$5.8\% & 1.5\% & 7.3\% & 4.3\% & 7.2\% \\
18 & 16.4\% & $-$3.3\% & $-$0.2\% & $-$0.1\% & $-$0.2\% & 18 & 11.1\% & $-$13.8\% & $-$5.6\% & $-$4.3\% & $-$5.7\% \\
26 & 14.5\% & $-$1.9\% & 0.1\% & 0.0\% & 0.0\% & 26 & 3.8\% & $-$7.2\% & 0.0\% & $-$0.6\% & $-$0.1\% \\
38 & 19.2\% & $-$1.8\% & 0.1\% & 0.1\% & 0.1\% & 38 & 3.9\% & $-$6.7\% & 0.1\% & $-$0.6\% & 0.1\% \\
\botrule
\end{tabular}
\end{table}

\begin{table}[h!]
\caption{Same as Table~\ref{tab:scheme2v1}, but for a proton speed of $v=6.3\,$a.u.}
\tiny
\label{tab:scheme2v6}
\begin{tabular}{crrrrr|crrrrr}
\toprule
\multicolumn{6}{c|}{state 1 (B$_1$)} & \multicolumn{6}{c}{state 2 (A$_2$)} \\
\midrule
\multicolumn{6}{c|}{$R=5$} & \multicolumn{6}{c}{$R=5$} \\
\midrule
$N_{\mathrm{LL}}\backslash N_v$ & 
\multicolumn{1}{c}{3} & 
\multicolumn{1}{c}{5} & 
\multicolumn{1}{c}{6} & 
\multicolumn{1}{c}{7} & 
\multicolumn{1}{c|}{9} &
$N_{\mathrm{LL}}\backslash N_v$ & 
\multicolumn{1}{c}{3} & 
\multicolumn{1}{c}{5} & 
\multicolumn{1}{c}{6} & 
\multicolumn{1}{c}{7} & 
\multicolumn{1}{c}{9} \\
\midrule
6 & 13.3\% & 10.7\% & 11.1\% & 11.1\% & 11.1\% & 6 & $-$84.4\% & $-$92.2\% & $-$31.8\% & $-$34.5\% & $-$32.3\% \\
14 & 22.5\% & 16.7\% & 16.9\% & 16.9\% & 16.9\% & 14 & $-$31.3\% & 20.8\% & 32.8\% & 31.3\% & 32.6\% \\
18 & 27.0\% & 16.3\% & 16.4\% & 16.4\% & 16.4\% & 18 & $-$39.3\% & $-$16.5\% & 6.5\% & 6.1\% & 6.3\% \\
26 & 25.1\% & 16.5\% & 16.6\% & 16.6\% & 16.6\% & 26 & $-$35.9\% & $-$0.5\% & 17.8\% & 16.9\% & 17.6\% \\
38 & 27.8\% & 16.5\% & 16.6\% & 16.6\% & 16.6\% & 38 & $-$36.1\% & 0.4\% & 18.0\% & 17.6\% & 17.8\% \\
\midrule
\multicolumn{6}{c|}{$R=10$} & \multicolumn{6}{c}{$R=10$} \\
\midrule
$N_{\mathrm{LL}}\backslash N_v$ & 
\multicolumn{1}{c}{3} & 
\multicolumn{1}{c}{5} & 
\multicolumn{1}{c}{6} & 
\multicolumn{1}{c}{7} & 
\multicolumn{1}{c|}{9} &
$N_{\mathrm{LL}}\backslash N_v$ & 
\multicolumn{1}{c}{3} & 
\multicolumn{1}{c}{5} & 
\multicolumn{1}{c}{6} & 
\multicolumn{1}{c}{7} & 
\multicolumn{1}{c}{9} \\
\midrule
6 & $-$4.9\% & $-$7.2\% & $-$6.8\% & $-$6.8\% & $-$6.8\% & 6 & $-$86.7\% & $-$93.3\% & $-$31.1\% & $-$34.4\% & $-$31.8\% \\
14 & 1.9\% & $-$2.7\% & $-$2.5\% & $-$2.5\% & $-$2.5\% & 14 & $-$31.1\% & $-$4.1\% & 8.8\% & 7.0\% & 8.5\% \\
18 & 5.9\% & $-$2.9\% & $-$2.7\% & $-$2.7\% & $-$2.8\% & 18 & $-$43.2\% & $-$33.2\% & $-$10.6\% & $-$11.1\% & $-$10.9\% \\
26 & 4.2\% & $-$2.8\% & $-$2.6\% & $-$2.6\% & $-$2.7\% & 26 & $-$38.0\% & $-$20.7\% & $-$2.3\% & $-$3.3\% & $-$2.6\% \\
38 & 6.4\% & $-$2.7\% & $-$2.6\% & $-$2.6\% & $-$2.6\% & 38 & $-$38.2\% & $-$20.3\% & $-$2.2\% & $-$2.6\% & $-$2.4\% \\
\midrule
\multicolumn{6}{c|}{$R=15$} & \multicolumn{6}{c}{$R=15$} \\
\midrule
$N_{\mathrm{LL}}\backslash N_v$ & 
\multicolumn{1}{c}{3} & 
\multicolumn{1}{c}{5} & 
\multicolumn{1}{c}{6} & 
\multicolumn{1}{c}{7} & 
\multicolumn{1}{c|}{9} &
$N_{\mathrm{LL}}\backslash N_v$ & 
\multicolumn{1}{c}{3} & 
\multicolumn{1}{c}{5} & 
\multicolumn{1}{c}{6} & 
\multicolumn{1}{c}{7} & 
\multicolumn{1}{c}{9} \\
\midrule
6 & $-$2.0\% & $-$4.3\% & $-$3.9\% & $-$4.0\% & $-$3.9\% & 6 & $-$86.4\% & $-$93.2\% & $-$31.2\% & $-$34.5\% & $-$31.9\% \\
14 & 5.1\% & 0.3\% & 0.4\% & 0.4\% & 0.4\% & 14 & $-$28.7\% & $-$1.4\% & 11.5\% & 9.7\% & 11.2\% \\
18 & 9.2\% & 0.1\% & 0.2\% & 0.2\% & 0.2\% & 18 & $-$41.0\% & $-$30.9\% & $-$8.4\% & $-$8.9\% & $-$8.7\% \\
26 & 7.5\% & 0.2\% & 0.3\% & 0.3\% & 0.3\% & 26 & $-$35.7\% & $-$18.3\% & 0.1\% & $-$0.9\% & $-$0.2\% \\
38 & 9.8\% & 0.2\% & 0.3\% & 0.3\% & 0.3\% & 38 & $-$35.8\% & $-$17.8\% & 0.2\% & $-$0.2\% & 0.0\% \\
\botrule
\end{tabular}
\end{table}

In Tables~\ref{tab:scheme2v1} and \ref{tab:scheme2v6}, we report the relative errors of Scheme 2 with respect to the reference data as a function of the grid sizes $R$, $N_{\mathrm{LL}}$, and $N_v$. To provide a higher resolution of the data, we additionally include the complete set of results for $N_v=5$ and $N_v=7$. Simultaneously, we removed $N_v=12$ from both tables as the accuracy of the corresponding quadratures was essentially identical to $N_v=9$ in all cases studied.

In contrast to the previous quadrature schemes, the results converge rapidly as the grid sizes are increased. In particular, the convergence is systematic with respect to the size of the angular quadrature schemes. This allows us to determine the most efficient quadratures that achieve a given accuracy target. Considering first the 10\% relative accuracy target, we see that the quadrature with $R=10$, $N_{\mathrm{LL}}=14$, and $N_v=6$ or $N_v=7$ is consistently able to reach this level for all states and proton velocities considered. For a uniform reproduction of the reference results with relative error smaller than 5\%, one has to move to the quadrature with $R=10$, $N_{\mathrm{LL}}=26$, and $N_v=6$ or $N_v=7$. Finally, for the 1\% accuracy target, the grid with $R=15$, $N_{\mathrm{LL}}=26$, and $N_v=6$ or $N_v=7$ is sufficient for all states and proton velocities considered. Additionally, we see that $R=5$ is too small for reliable reproduction of the reference results, irrespective of the remaining grid parameters, and the same holds for $N_v=3$ and $N_v=5$. Moreover, the non-canonical Lebedev-Laikov quadrature with $18$ points is not an attractive alternative for the present purposes. While in some cases it achieves higher accuracy than the slightly smaller 14-point grid, the improvement is not universal, and deterioration of the results is observed in several cases. It is also notable that $N_v=6$ is sufficient in essentially all cases, even at the most demanding accuracy level, and further increasing this parameter brings no appreciable improvement in accuracy. Therefore, we do not find it necessary to use more advanced quadrature schemes than the trapezoidal rule for this degree of freedom.

To sum up the analysis of Scheme 2, we identified potential candidates quadratures for each target accuracy level: $R=10$, $N_{\mathrm{LL}}=14$, $N_v=7$ for 10\%, $R=10$, $N_{\mathrm{LL}}=26$, and $N_v=7$ for 5\%, and $R=15$, $N_{\mathrm{LL}}=26$, and $N_v=7$ for 1\%. Note that, in principle, comparable levels of accuracy are offered by the same quadratures but with $N_v=6$ instead of $N_v=7$. However, as discussed further in the text, grids with $N_v=7$ achieve a larger reduction in the total number of trajectories than those with $N_v=6$ once the molecular point-group symmetry is exploited.

The three grids singled out above require evaluating 840, 1560, and 2340 independent proton trajectories, respectively (accounting for $N_v - 1 = 6$ distinct angles in $\varphi_v$). While this number will be reduced  by exploiting the spatial symmetry of the water molecule as described further in the text, we can already compare the trajectory counts with the previous schemes. For example, in Scheme 1 one requires $R=10$ radial points and $N=6$ angular points in each angular dimension for consistent reproduction of the reference results at approximately 10\% accuracy target in all examples considered. After removing duplicate $0$ and $2\pi$ endpoints in $\varphi_s$ and $\varphi_v$, that grid requires about 1500 trajectories, that is nearly $1.8$ times as many as Scheme 2 with $R=10$, $N_{\mathrm{LL}}=14$, and $N_v=7$, while Scheme 2 stays well within the 10\% target across all cases and converges much more systematically. Moreover, these savings grow to an order of magnitude at the 5\% and 1\% accuracy targets. Therefore, Scheme 2 has a clear advantage in all regards.

\subsection{Scheme 3: Becke multicenter method}

All quadrature schemes considered thus far in the paper, as well as several other alternatives tested at a preliminary stage, can be viewed as single-center approaches. In other words, the integration over the radial and angular degrees of freedom is carried out around a predefined origin of the coordinate system. One can argue that a faster convergence with the number of proton trajectories can be achieved using a quadrature that naturally adapts to the geometry of the molecule. In fact, this observation underlies the multicenter Becke quadrature~\cite{becke1988multicenter} used routinely in density functional theory to evaluate exchange-correlation contributions to the molecular energy~\cite{treutler1995efficient,murray1993quadrature,stratmann1996achieving}. Although the Becke approach integrates over all of three-dimensional space rather than directly over the collision-trajectory parameters, we can return to Eq.~\eqref{eq:sigmaav} and note that $(b,\theta_s,\varphi_s)$ are the standard spherical coordinates of the point $\mathbf{s}_0$ relative to the origin. This leads to the equality $b\sin\theta_s\,db\,d\theta_s\,d\varphi_s = d\mathbf{s}_0 / |\mathbf{s}_0|$ for the volume elements and allows us to rewrite the integrand in an equivalent way:
\begin{align}
\label{eq:sigmaavr3}
    \sigma_{0\rightarrow f}(v) = \frac{1}{4\pi}\int_0^{2\pi} d\varphi_v\;
    \iiint \frac{d\mathbf{s}_0}{|\mathbf{s}_0|}\,
    p_{0\rightarrow f}(v,\mathbf{s}_0,\varphi_v),
\end{align}
where the integration over $\varphi_v$ is unchanged (with the velocity direction still lying in the plane perpendicular to $\mathbf{s}_0$), while the remaining three variables form a Cartesian volume integral over $\mathbf{s}_0 \in \mathbb{R}^3$. This reformulation enables the application of the Becke multicenter scheme (Scheme 3). To this end, one introduces atomic weight functions $w_A(\mathbf{s}_0)$ that equal unity at atom $A$ (and remain close to unity in its vicinity) while vanishing at the positions of all remaining atoms. The partition-of-unity constraint $\sum_A w_A(\mathbf{s}_0) = 1$ holds at every point in space, allowing us to split the integral as:
\begin{align}
\label{eq:sigmaavr3w}
    \sigma_{0\rightarrow f}(v) = \frac{1}{4\pi}\int_0^{2\pi} d\varphi_v\;
    \sum_A \iiint \frac{d\mathbf{s}_0}{|\mathbf{s}_0|}\,w_A(\mathbf{s}_0)\,
    p_{0\rightarrow f}(v,\mathbf{s}_0,\varphi_v).
\end{align}
Each atomic sub-integral containing $w_A(\mathbf{s}_0)$ is evaluated in spherical coordinates centered on atom $A$, using Gauss-Chebyshev quadrature of the second kind with $R$ points for the radial coordinate (with the same mapping as in Scheme 2) and Lebedev-Laikov quadrature with $N_{\mathrm{LL}}$ points for the angular coordinates. The resulting integrals are summed over all atoms $A$, while the outer integration over $\varphi_v$ is carried out using the trapezoidal rule on an equidistant grid of $N_v$ points.

In the practical construction of the weight functions $w_A(\mathbf{s}_0)$ we follow Ref.~\cite{becke1988multicenter} but without atomic size adjustments. First, for each pair of atoms $A$ and $B$, we introduce the confocal elliptical coordinate:
\begin{equation}
    \mu_{AB} = \frac{r_A - r_B}{R_{AB}},
\end{equation} 
where $r_A$ and $r_B$ are the distances from the point $\mathbf{s}_0$ to atoms $A$ and $B$, respectively, and $R_{AB}$ is the internuclear distance between them. Then the smoothed step functions $s(\mu_{AB})$ recommended in Ref.~\cite{becke1988multicenter} (using three iterations of the switching polynomial) are combined to form the unnormalized cell functions
\begin{equation}
    P_A(\mathbf{s}_0) = \prod_{B\neq A} s(\mu_{AB}).
\end{equation}
The weight functions are obtained by normalization:
\begin{equation}
    w_A(\mathbf{s}_0) = \frac{P_A(\mathbf{s}_0)}{\sum_B P_B(\mathbf{s}_0)}\,,
\end{equation}
which enforces $\sum_A w_A(\mathbf{s}_0) = 1$ at every point in space.

\begin{table}[h!]
\caption{Relative errors, see Eq.~\eqref{eq:re}, with respect to the reference of Scheme 3 with $R$ radial and $N_{\mathrm{LL}}$ angular points \emph{per atom}, and $N_v$ equidistant points for integration over $\varphi_v$ (speed of the proton: $v=1\,$a.u.).}
\label{tab:scheme3v1}
\begin{tabular}{crrrr|crrrr}
\toprule
\multicolumn{5}{c|}{state 1 (B$_1$)} & \multicolumn{5}{c}{state 2 (A$_2$)} \\
\midrule
\multicolumn{5}{c|}{$R=5$} & \multicolumn{5}{c}{$R=5$} \\
\midrule
$N_{\mathrm{LL}}\backslash N_v$ & \multicolumn{1}{c}{3} & \multicolumn{1}{c}{6} 
 & \multicolumn{1}{c}{9} & \multicolumn{1}{c|}{12} &
$N_{\mathrm{LL}}\backslash N_v$ & \multicolumn{1}{c}{3} & \multicolumn{1}{c}{6} 
 & \multicolumn{1}{c}{9} & \multicolumn{1}{c}{12}\\
\midrule
6 & 25.5\% & 12.7\% & 12.7\% & 12.7\% & 6 & 27.7\% & 9.5\% & 9.4\% & 9.5\% \\
14 & 15.6\% & $-$3.4\% & $-$3.4\% & $-$3.4\% & 14 & 19.1\% & 9.7\% & 9.6\% & 9.6\% \\
18 & 9.3\% & $-$9.2\% & $-$9.2\% & $-$9.2\% & 18 & $-$6.3\% & $-$11.5\% & $-$11.6\% & $-$11.5\% \\
26 & 12.0\% & $-$6.7\% & $-$6.7\% & $-$6.7\% & 26 & 4.6\% & $-$2.4\% & $-$2.5\% & $-$2.5\% \\
38 & 13.3\% & $-$5.9\% & $-$5.9\% & $-$5.9\% & 38 & 5.6\% & $-$2.0\% & $-$2.1\% & $-$2.1\% \\
\midrule
\multicolumn{5}{c|}{$R=10$} & \multicolumn{5}{c}{$R=10$} \\
\midrule
$N_{\mathrm{LL}}\backslash N_v$ & \multicolumn{1}{c}{3} & \multicolumn{1}{c}{6} 
 & \multicolumn{1}{c}{9} & \multicolumn{1}{c|}{12} &
$N_{\mathrm{LL}}\backslash N_v$ & \multicolumn{1}{c}{3} & \multicolumn{1}{c}{6} 
 & \multicolumn{1}{c}{9} & \multicolumn{1}{c}{12}\\
\midrule
6 & 41.1\% & 29.5\% & 29.5\% & 29.5\% & 6 & 24.3\% & 24.8\% & 24.7\% & 24.7\% \\
14 & 26.5\% & 7.7\% & 7.6\% & 7.7\% & 14 & 13.7\% & 20.0\% & 20.0\% & 19.9\% \\
18 & 14.2\% & $-$1.8\% & $-$1.9\% & $-$1.8\% & 18 & $-$2.8\% & $-$1.2\% & $-$1.3\% & $-$1.2\% \\
26 & 19.5\% & 2.2\% & 2.2\% & 2.2\% & 26 & 4.3\% & 7.9\% & 7.8\% & 7.8\% \\
38 & 20.3\% & 1.4\% & 1.3\% & 1.3\% & 38 & 4.3\% & 2.7\% & 2.6\% & 2.6\% \\
\midrule
\multicolumn{5}{c|}{$R=15$} & \multicolumn{5}{c}{$R=15$} \\
\midrule
$N_{\mathrm{LL}}\backslash N_v$ & \multicolumn{1}{c}{3} & \multicolumn{1}{c}{6} 
 & \multicolumn{1}{c}{9} & \multicolumn{1}{c|}{12} &
$N_{\mathrm{LL}}\backslash N_v$ & \multicolumn{1}{c}{3} & \multicolumn{1}{c}{6} 
 & \multicolumn{1}{c}{9} & \multicolumn{1}{c}{12}\\
\midrule
6 & 39.6\% & 27.8\% & 27.8\% & 27.9\% & 6 & 23.6\% & 1.9\% & 1.7\% & 1.9\% \\
14 & 25.4\% & 6.5\% & 6.5\% & 6.5\% & 14 & 12.0\% & 10.4\% & 10.3\% & 10.3\% \\
18 & 14.0\% & $-$2.5\% & $-$2.6\% & $-$2.5\% & 18 & $-$3.0\% & $-$6.5\% & $-$6.6\% & $-$6.6\% \\
26 & 18.9\% & 1.4\% & 1.3\% & 1.4\% & 26 & 3.4\% & 0.7\% & 0.6\% & 0.7\% \\
38 & 20.0\% & 0.5\% & 0.5\% & 0.5\% & 38 & 2.9\% & 0.4\% & 0.4\% & 0.4\% \\
\botrule
\end{tabular}
\end{table}

\begin{table}[h!]
\caption{Same as Table~\ref{tab:scheme3v1}, but for a proton speed of $v=6.3\,$a.u.}
\label{tab:scheme3v6}
\begin{tabular}{crrrr|crrrr}
\toprule
\multicolumn{5}{c|}{state 1 (B$_1$)} & \multicolumn{5}{c}{state 2 (A$_2$)} \\
\midrule
\multicolumn{5}{c|}{$R=5$} & \multicolumn{5}{c}{$R=5$} \\
\midrule
$N_{\mathrm{LL}}\backslash N_v$ & \multicolumn{1}{c}{3} & \multicolumn{1}{c}{6} 
 & \multicolumn{1}{c}{9} & \multicolumn{1}{c|}{12} &
$N_{\mathrm{LL}}\backslash N_v$ & \multicolumn{1}{c}{3} & \multicolumn{1}{c}{6} 
 & \multicolumn{1}{c}{9} & \multicolumn{1}{c}{12}\\
\midrule
6 & 60.6\% & 58.0\% & 58.0\% & 58.0\% & 6 & $-$56.2\% & $-$1.9\% & $-$2.4\% & $-$1.9\% \\
14 & 27.8\% & 19.1\% & 19.1\% & 19.1\% & 14 & $-$17.4\% & 11.6\% & 11.3\% & 11.5\% \\
18 & 16.1\% & 7.5\% & 7.5\% & 7.5\% & 18 & $-$42.3\% & $-$13.5\% & $-$13.7\% & $-$13.5\% \\
26 & 21.1\% & 12.5\% & 12.5\% & 12.5\% & 26 & $-$31.6\% & $-$2.8\% & $-$3.0\% & $-$2.8\% \\
38 & 18.8\% & 8.1\% & 8.1\% & 8.1\% & 38 & $-$31.1\% & $-$3.4\% & $-$3.6\% & $-$3.5\% \\
\midrule
\multicolumn{5}{c|}{$R=10$} & \multicolumn{5}{c}{$R=10$} \\
\midrule
$N_{\mathrm{LL}}\backslash N_v$ & \multicolumn{1}{c}{3} & \multicolumn{1}{c}{6} 
 & \multicolumn{1}{c}{9} & \multicolumn{1}{c|}{12} &
$N_{\mathrm{LL}}\backslash N_v$ & \multicolumn{1}{c}{3} & \multicolumn{1}{c}{6} 
 & \multicolumn{1}{c}{9} & \multicolumn{1}{c}{12}\\
\midrule
6 & 53.2\% & 50.6\% & 50.6\% & 50.6\% & 6 & $-$66.9\% & $-$3.1\% & $-$3.7\% & $-$3.2\% \\
14 & 17.5\% & 10.2\% & 10.2\% & 10.2\% & 14 & $-$23.6\% & 18.0\% & 17.8\% & 18.0\% \\
18 & 5.4\% & $-$1.3\% & $-$1.3\% & $-$1.3\% & 18 & $-$37.9\% & $-$5.0\% & $-$5.3\% & $-$5.0\% \\
26 & 10.6\% & 3.7\% & 3.6\% & 3.7\% & 26 & $-$31.7\% & 4.8\% & 4.6\% & 4.8\% \\
38 & 7.9\% & $-$0.8\% & $-$0.8\% & $-$0.8\% & 38 & $-$31.5\% & 1.3\% & 1.1\% & 1.3\% \\
\midrule
\multicolumn{5}{c|}{$R=15$} & \multicolumn{5}{c}{$R=15$} \\
\midrule
$N_{\mathrm{LL}}\backslash N_v$ & \multicolumn{1}{c}{3} & \multicolumn{1}{c}{6} 
 & \multicolumn{1}{c}{9} & \multicolumn{1}{c|}{12} &
$N_{\mathrm{LL}}\backslash N_v$ & \multicolumn{1}{c}{3} & \multicolumn{1}{c}{6} 
 & \multicolumn{1}{c}{9} & \multicolumn{1}{c}{12}\\
\midrule
6 & 54.6\% & 50.7\% & 50.7\% & 50.7\% & 6 & $-$66.7\% & $-$16.1\% & $-$16.6\% & $-$16.0\% \\
14 & 18.8\% & 10.9\% & 10.8\% & 10.9\% & 14 & $-$23.9\% & 12.3\% & 12.1\% & 12.3\% \\
18 & 6.7\% & $-$0.8\% & $-$0.9\% & $-$0.8\% & 18 & $-$39.4\% & $-$8.6\% & $-$8.9\% & $-$8.6\% \\
26 & 11.9\% & 4.2\% & 4.2\% & 4.2\% & 26 & $-$32.8\% & 0.4\% & 0.1\% & 0.3\% \\
38 & 9.0\% & $-$0.3\% & $-$0.3\% & $-$0.3\% & 38 & $-$32.6\% & $-$0.1\% & $-$0.3\% & $-$0.1\% \\
\botrule
\end{tabular}
\end{table}

In Tables~\ref{tab:scheme3v1} and \ref{tab:scheme3v6}, we report the relative errors of Scheme~3 for the same excited states and proton speeds as in the previous sections. We report $N_v=3,6,9,12$ here, because $N_v=5$ proved insufficiently accurate (just as in Scheme 2) while the results for $N_v=7$ were nearly identical to those for $N_v=6$. We see that Scheme~3 is reasonably efficient in delivering results with required accuracy. For example, the quadrature with $R=10$ radial points, $N_{\mathrm{LL}}=18$ points of the Lebedev-Laikov quadrature, and $N_v=6$ equidistant points for integration over the $\varphi_v$ variable, consistently delivers relative accuracy of 5\% or better in all test cases considered. While this grid size is smaller than in Scheme~2 for the same accuracy target, one has to keep in mind that the sub-integrations around each atom carried out in Scheme~3 increase the total number of trajectories to $N_{\mathrm{atom}}\cdot R\cdot N_{\mathrm{LL}}\cdot (N_v-1)$, instead of $R\cdot N_{\mathrm{LL}}\cdot (N_v-1)$ for Scheme~2. Therefore, for the water molecule the parameters $R=10$, $N_{\mathrm{LL}}=18$, $N_v=6$ correspond to $2700$ total trajectories. This number is roughly two times smaller than in Scheme~1 (or in the reference method) for the same 5\% accuracy target, so clearly Scheme~3 retains an advantage here. However, this advantage is lost when comparing with Scheme~2, where $R=10$, $N_{\mathrm{LL}}=26$, and $N_v=7$ gives $1560$ trajectories, roughly two times less than in Scheme~3. Similar conclusions hold when considering other levels of accuracy, leading to the conclusion that the Becke multicenter approach is roughly two times more efficient than Scheme~1 (or the reference method), but is about two times less efficient than the single-center approach in Scheme~2. 

Although the performance of Scheme~3 for water is inferior to that of Scheme~2, multicenter ideas may still be worth exploring for larger, spatially extended molecules. Single-center schemes rely on expanding the radial and angular grids around a single origin, which for an extended or hollow molecule (such as a ring or biomolecular fragment) may lie in a region with little electronic density. By centering sub-grids directly on the atoms, a multicenter approach concentrates sampling points where the transition densities reside. However, because Eq.~\eqref{eq:sigmaavr3w} still refers to a global origin through $1/\vert{}\mathbf{s}_0\vert{}$ and the condition $\mathbf{s}_0 \cdot \mathbf{v} = 0$, a potential improvement might be possible by partitioning the trajectory space itself (e.g., via weights based on each trajectory's distance of closest approach to the individual atoms) rather than partitioning solely based on the point $\mathbf{s}_0$.

\subsection{Application of the point group symmetry}
\label{sec:group}

Exploiting molecular point-group symmetry to reduce the number of required projectile trajectories has been applied in semiclassical ion-molecule collision studies~\cite{Errea1997,Gabas2012,Murakami2012,Errea2013,Mendez2025}. In most collision applications, however, the equivalence of symmetry-related trajectories is invoked on geometric grounds without explicitly stating the general group-theoretical prerequisites. Because a central aim of the present work is to design quadrature schemes that carry over to more elaborate non-perturbative models, it is worthwhile to briefly formalize this reduction within general time-dependent quantum mechanics. Doing so clarifies the exact conditions under which symmetry reduction applies and cleanly separates general results from artifacts present only in first-order perturbation theory. To keep the discussion reasonably general, we consider an arbitrary molecule possessing finite point-group symmetry. As long as we restrict the analysis to Abelian groups (or subgroups), the formalism is not significantly more complicated than treating the water molecule alone, which justifies adopting this broader approach.

Let $G$ be an Abelian point group (or Abelian subgroup) of the clamped-nuclei target molecule, with the coordinate origin chosen to be invariant under all operations in $G$. Each symmetry operation $g\in G$ is represented by a three-dimensional orthogonal matrix $O_g\in O(3)$ acting on coordinates in $\mathbb{R}^3$. Simultaneously, when acting on the $N$-electron Hilbert space, each $g$ is represented by a time-independent unitary operator $\hat{U}_g$ acting on the spatial coordinates of the electrons~\cite{cotton1971chemical}. The two representations are related through:
\begin{align}
    \hat{U}_g \Psi_n(\mathbf{r}_1,\ldots,\mathbf{r}_N) = 
    \Psi_n(O_g^{-1}\,\mathbf{r}_1,\ldots,O_g^{-1}\,\mathbf{r}_N),
\end{align}
and similarly when acting on other $N$-electron objects. 

First, we consider the symmetry transformation of the total Hamiltonian of the system. It is convenient to write it as $H(t;\mathbf{s}_0,\mathbf{v}) = H_0 + V(t;\mathbf{s}_0,\mathbf{v})$ for a given proton trajectory $\mathbf{R}(t)=\mathbf{s}_0+\mathbf{v} t$. The operators $\hat{U}_g$ commute with the Hamiltonian $H_0$ for the isolated molecule and hence it is straightforward to show that the total Hamiltonian transforms as:
\begin{align}
\label{eq:htrans}
    \hat{U}_g H(t;\mathbf{s}_0,\mathbf{v}) \hat{U}_g^\dagger = H(t;O_g\mathbf{s}_0,O_g\mathbf{v}),
\end{align}
because the orthogonal operations $O_g$ preserve the length of any vector. In short, the transformation of the Hamiltonian by the symmetry operation $g\in G$ replaces the original trajectory of the proton $\mathbf{R}(t)$ by its partner $O_g\mathbf{R}(t)$.

Our first goal is to show that the excitation probabilities $p_{0\rightarrow f}(\mathbf{s}_0,\mathbf{v})$ and $p_{0\rightarrow f}(O_g\mathbf{s}_0,O_g\mathbf{v})$ are the same. To make the conclusions valid outside the first Born approximation framework, we use a general expression for the transition probability that is based solely on the postulates of quantum mechanics:
\begin{align}
\begin{split}
    p_{0\rightarrow f}(\mathbf{s}_0,\mathbf{v}) = \lim_{\substack{t_0 \to -\infty \\ t \to +\infty}}
    |\langle \Psi_f | \mathcal{U}(t,t_0;\mathbf{s}_0,\mathbf{v})|\Psi_0\rangle|^2,
\end{split}
\end{align}
where $\mathcal{U}(t,t_0;\mathbf{s}_0,\mathbf{v})$ is the time-evolution operator obtained by solving the time-dependent equation:
\begin{align}
    i\partial_t\,\mathcal{U}(t,t_0;\mathbf{s}_0,\mathbf{v}) = 
    H(t;\mathbf{s}_0,\mathbf{v})\,\mathcal{U}(t,t_0;\mathbf{s}_0,\mathbf{v}),
\end{align}
subject to the initial condition $\mathcal{U}(t_0,t_0;\mathbf{s}_0,\mathbf{v})=1$. The conclusions obtained within this formalism remain valid for approximate methods as well, provided that the approximate propagator and initial/final wavefunctions preserve the same spatial symmetries as their exact counterparts.

As the operators $\hat{U}_g$ are time-independent and the transformation properties of the Hamiltonian under $g\in G$ are known from Eq.~\eqref{eq:htrans}, one finds:
\begin{align}
\label{eq:utrans}
    \mathcal{U}(t,t_0;O_g\mathbf{s}_0,O_g\mathbf{v}) = 
    \hat{U}_g\,\mathcal{U}(t,t_0;\mathbf{s}_0,\mathbf{v}) \hat{U}_g^\dagger.
\end{align}
Consider now the excitation probability for the transformed trajectory:
\begin{align}
\begin{split}
    p_{0\rightarrow f}(O_g\mathbf{s}_0,O_g\mathbf{v}) &= 
    \lim_{\substack{t_0 \to -\infty \\ t \to +\infty}}
    |\langle \Psi_f | \mathcal{U}(t,t_0;O_g\mathbf{s}_0,O_g\mathbf{v}) |\Psi_0\rangle|^2 \\
    &= \lim_{\substack{t_0 \to -\infty \\ t \to +\infty}}
    |\langle \Psi_f | \hat{U}_g\,\mathcal{U}(t,t_0;\mathbf{s}_0,\mathbf{v}) \hat{U}_g^\dagger |\Psi_0\rangle|^2,
\end{split}
\end{align}
Because $G$ is Abelian, all of its irreducible representations are one-dimensional and the operators $\hat{U}_g$ commute both with $H_0$ and with one another. Consequently, the eigenstates of $H_0$ can be chosen as simultaneous eigenstates of all $\hat{U}_g$ (and are automatically so in the absence of accidental degeneracy):
\begin{align}
    \hat{U}_g |\Psi_0\rangle = \chi_0(g)|\Psi_0\rangle, \qquad
    \hat{U}_g |\Psi_f\rangle = \chi_f(g)|\Psi_f\rangle,
\end{align}
where $\chi_0(g)$ and $\chi_f(g)$ are the characters of the irreducible representations of the group to which the initial and final states, respectively, belong. This leads to:
\begin{align}
\begin{split}
    p_{0\rightarrow f}(O_g\mathbf{s}_0,O_g\mathbf{v}) &= 
    \lim_{\substack{t_0 \to -\infty \\ t \to +\infty}} |\chi_0^*(g)\,\chi_f(g)|^2
    |\langle \Psi_f | \mathcal{U}(t,t_0;\mathbf{s}_0,\mathbf{v}) |\Psi_0\rangle|^2 = 
    p_{0\rightarrow f}(\mathbf{s}_0,\mathbf{v}),
\end{split}
\end{align}
because all characters have unit modulus.

This leads to the first way in which point-group symmetry can be exploited: for each orbit of symmetry-related trajectories $\{O_g \mathbf{R}(t) : g\in G\}$, the excitation probability needs to be computed for only a single representative, as all other members yield identical probabilities. In practice, we implemented this reduction as follows. Every quadrature scheme generates a pool of trajectories without any symmetry considerations. Provided that symmetry-equivalent grid nodes carry identical quadrature weights (which holds for all grids aligned with $G$ considered here), each trajectory is initially assigned a multiplicity weight equal to one (distinct from its quadrature weight). For each trajectory $\mathbf{R}(t)$ in the initial pool, we generate all of its partners $O_g \mathbf{R}(t)$, $g\in G$, and compare them against the remaining trajectories in the current pool. If another trajectory $\mathbf{R}'(t)$ in the pool matches $O_g \mathbf{R}(t)$ for any $g\in G$, $\mathbf{R}'(t)$ is removed from the pool and the multiplicity weight of the parent trajectory $\mathbf{R}(t)$ is incremented by one (or more generally, its quadrature weight can simply be increased by that of $\mathbf{R}'(t)$). These operations are repeated for every trajectory in the initial pool, skipping only those that were removed at earlier steps. Once we reach the end of the process, all redundant trajectories have been removed. When summing over the remaining trajectories to evaluate the averaged cross sections, the contribution of each trajectory is multiplied by its final multiplicity weight. In the best-case scenario, this reduces the number of independent trajectories to be evaluated by a factor of $\vert{}G\vert{}$ (the order of the group). In practice, this reduction is lower, because not every trajectory has $|G|-1$ distinct partners. For example, in the water molecule, any trajectory lying within one of the two $\sigma_v$ mirror planes generates only one distinct partner, even though the order of the $C_{2v}$ point group is $4$. Finally, note that this reduction is independent of the irreducible representations to which the initial and final states belong: it applies to any combination and yields the exact same reduced list of trajectories.

There is also another method by which the number of trajectories can be reduced. While the previous approach identifies trajectories that are equivalent by symmetry, this method eliminates trajectories that give identically zero transition amplitude. Assume that for a given trajectory $\mathbf{R}(t)$ there exists at least one element $g\in G$ such that $O_g \mathbf{R}(t) = \mathbf{R}(t)$ for all $t$, i.e., the trajectory is invariant under this symmetry operation at every moment in time. As this condition necessarily implies that $O_g\mathbf{s}_0 = \mathbf{s}_0$ and $O_g\mathbf{v}=\mathbf{v}$, we see from Eq.~\eqref{eq:htrans} that $\hat{U}_g H(t;\mathbf{s}_0,\mathbf{v}) \hat{U}_g^\dagger = H(t;\mathbf{s}_0,\mathbf{v})$. This is equivalent to the statement that the total Hamiltonian of the system, not only the isolated molecule part, commutes with $\hat{U}_g$. From Eq.~\eqref{eq:utrans}, the same is then true for the propagator $\mathcal{U}(t,t_0;\mathbf{s}_0,\mathbf{v})$. Consider now the transition matrix element $\langle \Psi_f | \hat{U}_g\,\mathcal{U}(t,t_0;\mathbf{s}_0,\mathbf{v}) \hat{U}_g^\dagger |\Psi_0\rangle$. On one hand, one can eliminate the operator $\hat{U}_g$ from this formula by commuting it with the propagator and using the fact that it is unitary. On the other hand, we can simply act with $\hat{U}_g$ and $\hat{U}_g^\dagger$ on the wavefunctions in the bra and ket, respectively, generating the corresponding characters, similarly as in the previous paragraphs. This leads to the equality:
\begin{align}
    \langle \Psi_f | \mathcal{U}(t,t_0;\mathbf{s}_0,\mathbf{v}) |\Psi_0\rangle = 
    \chi_f(g)\,\chi_0^*(g)\,\langle \Psi_f | \mathcal{U}(t,t_0;\mathbf{s}_0,\mathbf{v}) |\Psi_0\rangle.
\end{align}
If $\chi_f(g)\,\chi_0^*(g)\neq 1$, the only way to avoid a contradiction is to make the matrix element $\langle \Psi_f | \mathcal{U}(t,t_0;\mathbf{s}_0,\mathbf{v}) |\Psi_0\rangle$ equal to zero. Consequently, this trajectory has strictly zero excitation probability.

This selection procedure is straightforwardly incorporated into the trajectory generation algorithm described above. We assume that the transition originates from a totally symmetric (e.g., closed-shell) ground electronic state, so that $\chi_0(g)=1$ for all $g\in G$ (otherwise, the general condition $\chi_f(g)\chi_0^*(g)\neq 1$ is used). When the partner trajectories $O_g \mathbf{R}(t)$, $g\in G$, are generated from each $\mathbf{R}(t)$ from the initial pool, we check if $O_g \mathbf{R}(t)=\mathbf{R}(t)$ for any $g$. If this is not the case, the algorithm proceeds unimpeded. If the opposite is true, for each $g$ such that $O_g \mathbf{R}(t)=\mathbf{R}(t)$ we read the characters $\chi_f(g)$ of the irreducible representation of the final electronic state from the look-up table. If for any $g$ that leaves $\mathbf{R}(t)$ invariant we have $\chi_f(g)\neq 1$, the excitation probability for this trajectory must be zero and hence it is permanently removed from the pool. Note that the list of trajectories generated in this way depends on the symmetry of the state. Therefore, a different list of trajectories and weights must be employed depending on the irreducible representation of the final state of interest.

The above analysis establishes a rigorous framework that distinguishes genuine constraints imposed by point-group symmetry in general quantum dynamics from accidental symmetries that arise only in simplified models of the transition probability. For example, in the approach described in Sec.~\ref{sec:model} based on the first Born approximation, one can recognize an additional symmetry obtained by the exchange $\mathbf{v}\rightarrow-\mathbf{v}$. Indeed, as this operation is equivalent to the replacement $V(t)\rightarrow V(-t)$, it leads only to the complex conjugation of the transition amplitude in Eq.~\eqref{eq:transm} for real electronic wavefunctions and hence leaves the excitation probability unchanged. However, this extra symmetry would not hold in more advanced, in particular non-perturbative models (it is broken already in second-order perturbation theory). Additional symmetries also arise for head-on collisions with $b=0$. However, such trajectories give zero contribution to the cross sections due to the presence of the volume element in Eq.~\eqref{eq:sigmaav} and hence do not require separate treatment. Instead, such trajectories are automatically excluded from the pool by using an open quadrature for the impact-parameter integration, as done in the present work.

\subsection{Discussion and recommendations}

Before moving on to further tests and final recommendations, it is worth noting several alternative integration schemes that were considered or tested at an early stage of this work, but were set aside based on theoretical considerations or preliminary results. The first alternative relies on Monte Carlo importance sampling of the trajectories, in which $\mathbf{s}_0$ is sampled from the averaged electronic density of the states of interest, following Eq.~\eqref{eq:sigmaavr3}, and $\varphi_v$ is drawn uniformly on $[0,2\pi)$. However, we found that even reaching a modest accuracy level of 10\% requires several thousand trajectories, significantly more than in the deterministic quadratures considered above. It appears that the four-dimensional parameter space of the impact-parameter method is too low-dimensional for standard Monte Carlo sampling to compete with smooth deterministic quadratures. While quasi-Monte Carlo methods~\cite{caflisch1998monte,niederreiter1992random} and Smolyak sparse grids~\cite{smolyak1963quadrature,bungartz2004sparse} converge faster than standard Monte Carlo, they are also unlikely to outperform tailored spherical quadratures such as Scheme~2 in four dimensions, especially once point-group symmetry reduction is taken into account. Another alternative employs spherical $t$-designs~\cite{delsarte1991spherical,graf2009sampling,Blech2024} on the unit three-sphere $S^3$, which integrate directly over the three orientational angles and integrate all Wigner $D_{mm'}^l$ matrices exactly up to degree $l = \lfloor t/2 \rfloor$ (while retaining Gauss-Chebyshev quadrature for the impact parameter $b$). Because these quadratures avoid the $S^2 \times S^1$ product structure, they offer a modest reduction in the raw number of orientational points compared with Scheme~2 at a given order. However, standard spherical $t$-designs on $S^3$ are generally not invariant under molecular point-group operations (in particular mirror reflections), making them poorly suited for symmetry reduction. For water, once the symmetry reduction described in Sec.~\ref{sec:group} was applied, the number of independent trajectories required by a spherical $t$-design on $S^3$ was actually about 50\% larger than in Scheme~2 at the same order (although such designs could remain attractive for molecules with no spatial symmetry, i.e., $C_1$). Finally, we remark that instead of putting the Lebedev grid on $\hat{\mathbf{s}}_0$ and rotating $\mathbf{v}$ around it, one can apply a Lebedev grid to the projectile velocity direction $\hat{\mathbf{v}} \in S^2$ and integrate over the 2D impact-parameter plane $\mathbf{s}_0 \perp \hat{\mathbf{v}}$ using polar $(b, \phi_b)$ quadratures. However, this alternative factorization yielded no appreciable improvement in accuracy when applied in Scheme~2.

Based on the analysis and numerical data from the previous sections, we select the quadrature from Scheme 2 with $R=10$, $N_{\mathrm{LL}}=14$, $N_v=7$ for the 10\% accuracy target, $R=10$, $N_{\mathrm{LL}}=26$, $N_v=7$ for 5\% accuracy target, and $R=15$, $N_{\mathrm{LL}}=26$, $N_v=7$ for the 1\% accuracy target. For easier reference in the remainder of the text, we call these quadratures ``coarse'', ``normal'' and ``fine'', respectively. Before applying the point-group symmetry reduction for water, these grids contain $840$, $1560$, and $2340$ unique trajectories, respectively. Note that very comparable accuracy is offered by the corresponding grids with $N_v=6$, which have fewer trajectories in the initial pool. However, the grids with $N_v=7$ yield a substantially larger reduction in total trajectory count once the point-group symmetry elimination procedure is applied. For example, eliminating the symmetry-equivalent trajectories from the $R=10$, $N_{\mathrm{LL}}=14$, $N_v=7$ quadrature yields $220$ unique trajectories, while for $R=10$, $N_{\mathrm{LL}}=14$, $N_v=6$ this number becomes $360$. The reason for this counterintuitive behavior lies in how the angular grid transforms under the symmetry operations of the $C_{2v}$ point group. For a symmetry-equivalent partner $O_g \mathbf{R}(t)$ to be eliminated from the pool, it must also belong to the original quadrature grid. Under the reflections and rotation in $C_{2v}$, the velocity azimuth transforms via $\varphi_v \mapsto -\varphi_v$, $\varphi_v \mapsto \pi - \varphi_v$, and $\varphi_v \mapsto \varphi_v + \pi$. When the number of distinct angular steps $N_v - 1$ is even, as for $N_v = 7$ ($6$ distinct angles spaced by $60^\circ$), every grid angle has its shifted ($\varphi_v + \pi$) and reflected ($\pi - \varphi_v$, $-\varphi_v$) partners present in the grid, so the full fourfold $C_{2v}$ symmetry is preserved and the pool is reduced by nearly a factor of $4$ (from $840$ to $220$). By contrast, when $N_v - 1$ is odd, as for $N_v = 6$ ($5$ distinct angles spaced by $72^\circ$), the transformations $\varphi_v \mapsto \pi - \varphi_v$ and $\varphi_v \mapsto \varphi_v + \pi$ map grid nodes onto points lying strictly between nodes. Consequently, the mirror-reflection partners of non-polar trajectories are absent from the pool, leaving effectively only a twofold symmetry reduction (from $700$ to $360$). More generally, choosing an odd $N_v$ (an even number of subintervals) ensures compatibility with $C_{2v}$ symmetry reduction.

In summary, once symmetry-equivalent trajectories are eliminated using the procedure described in Sec.~\ref{sec:group}, we are left with $220$, $400$, and $600$ trajectories in the coarse, normal, and fine grids, respectively. Further reductions are possible by specializing the quadrature to a given point group symmetry of the final electronic states and eliminating trajectories that bring zero contribution to the cross sections. For example, for states of B$_1$ symmetry, an additional $20$ trajectories can be eliminated from the coarse grid, reducing the total count to $200$. However, because this second reduction stage renders the trajectory list state-dependent, we focus here on the universal grids obtained after the first stage alone.

In addition to these three general-purpose grids, we also consider a more economical quadrature designed to achieve 10\% accuracy for all states of symmetry \emph{other than} A$_2$. The rationale for this special treatment is that transitions from the ground state to A$_2$ states are dipole-forbidden. Consequently, proton-induced excitation cross sections for such states are typically smaller than those for dipole-allowed states. In particular, in the high-velocity perturbative regime, Bethe theory~\cite{Bethe1930,Inokuti1971} predicts that excitation cross sections for dipole-allowed states decay asymptotically as $\ln v / v^2$ for large $v$, whereas those for dipole-forbidden states decay faster, as $1/v^2$. Although this asymptotic hierarchy does not necessarily hold in the low-velocity non-perturbative regime, dipole-forbidden states are frequently neglected in models based on optical oscillator-strength data~\cite{miller1973,dingfelder2000}. To address applications in which A$_2$ states are omitted, we propose Scheme 2 with $R=10$, $N_{\mathrm{LL}}=6$, and $N_v=7$. Further in the text, we refer to this quadrature as ``special''. Its size is particularly modest: $360$ trajectories in the initial pool, reduced to only $100$ once symmetry-equivalent trajectories are eliminated. Further state-specific reductions remain possible by discarding zero-probability trajectories (for example, removing $20$ additional trajectories for states of B$_1$ symmetry, leaving $80$). The explicit list of trajectories in the coarse, normal, fine, and special quadratures are given in the supplementary information, both prior and after the point-group symmetry reduction.

\begin{table}[h!]
\caption{Comparison of the relative error in the calculated cross sections using Scheme 2 with grid parameters $R$, $N_{\mathrm{LL}}$, and $N_v$, and the averaging method from Ref.~\cite{illescas2011}.}
\label{tab:comparisons}
\begin{tabular}{lrrrrr}
\toprule
quadrature & \multicolumn{5}{c}{state} \\
\midrule
 & $1^1$B$_1$ & $1^1$A$_2$ & $2^1$A$_1$ & $1^1$B$_2$ & $2^1$B$_2$ \\
\midrule
\multicolumn{6}{c}{$v=1.0\,$a.u.} \\
\midrule
10/14/7 (coarse) & $-$0.3\% & 1.9\% & $-$0.3\% & $-$1.0\% & $-$0.6\% \\
10/26/7 (normal) & $-$0.5\% & $-$2.7\% & 0.0\% & $-$0.2\% & $-$0.4\% \\
15/26/7 (fine) & 0.0\% & $-$0.6\% & 0.3\% & 0.5\% & 0.2\% \\
10/6/7 (special) & $-$7.6\% & $-$27.2\% & $-$0.7\% & $-$5.5\% & 3.0\% \\
Ref.~\cite{illescas2011} & $-$11.5\% & $-$58.2\% & $-$0.3\% & $-$6.4\% & 9.8\% \\
\midrule
\multicolumn{6}{c}{$v=6.3\,$a.u.} \\
\midrule
10/14/7 (coarse) & $-$2.5\% & 7.0\% & $-$1.8\% & $-$1.6\% & $-$0.2\% \\
10/26/7 (normal) & $-$2.6\% & $-$3.3\% & $-$1.7\% & $-$1.1\% & $-$0.2\% \\
15/26/7 (fine) & 0.3\% & $-$0.9\% & 0.9\% & 0.4\% & 0.1\% \\
10/6/7 (special) & $-$6.8\% & $-$34.4\% & $-$1.9\% & $-$6.8\% & 0.9\% \\
Ref.~\cite{illescas2011} & $-$4.7\% & $-$93.2\% & 0.9\% & $-$5.8\% & 1.3\% \\
\botrule
\end{tabular}
\end{table}

It is also interesting to compare, in terms of accuracy and size, the averaging schemes proposed in this work with the methods used in the literature for the same purpose. As it is impossible to test all proposed methods, we focus on the representative example from the work of Illescas and collaborators~\cite{illescas2011}. It is based on a six-point Newton-Cotes-type angular formula, originally introduced for ion-diatom collisions~\cite{Errea1997}, combined with four manually selected orientations of $\mathbf{s}_0$ (in the current notation) perpendicular to $\mathbf{v}$. This yields $24$ orientations in total, which reduce to $10$ using geometric symmetry arguments equivalent to the group-theoretical procedure in Sec.~\ref{sec:group}. For a fair comparison, we use the same $10$-point Gauss-Chebyshev quadrature of the second kind as in the present work for integration over the impact parameter $b$, which brings the total number of symmetry-unique trajectories to $100$. Clearly, this is an economical quadrature that remains practical even when computationally demanding methods are used to evaluate the excitation probabilities.

In Table~\ref{tab:comparisons} we compare the performance of the four quadrature schemes proposed in this work and the method from Ref.~\cite{illescas2011}. We include data for a larger set of the first five excited states of water. First, all four grids proposed in this work meet their stated accuracy targets across all five states (excluding the A$_2$ state for the special grid), with no outliers. For several states, the actual error is considerably smaller than the nominal target, though not uniformly so. As expected, the second (optically dark) excited state is the most challenging for all quadrature schemes. Considering the averaging scheme from Ref.~\cite{illescas2011}, we see that it offers a reasonable accuracy level for most states, though it slightly exceeds the 10\% threshold in some cases. For the dipole-forbidden A$_2$ state, however, the errors are very large ($-58.2\%$ for $v=1.0$ a.u. and $-93.2\%$ for $v=6.3$ a.u.), because 16 of its 24 axis-aligned orientations lie in the $xz$ or $yz$ mirror planes where A$_2$ transition probabilities vanish identically. We emphasize that this in no way invalidates the results of Ref.~\cite{illescas2011}, which focused on total electron-removal channels (ionization and charge transfer) and made no claim of universality for state-resolved bound excitations. The large errors of the scheme from Ref.~\cite{illescas2011} on the A$_2$ state make the comparison with our special grid especially natural, particularly because both require the same number of independent trajectories ($100$ at $R=10$). Both schemes exhibit comparable accuracy overall, although the special grid stays within the 10\% target for all dipole-allowed states considered and performs somewhat better on average (excluding the A$_2$ state).

Note that the numerical results reported thus far relied on the cc-pVDZ basis set. It is crucial to study whether the conclusions regarding the applicability of the proposed quadrature schemes translate to larger basis sets. While it would be computationally costly to generate reference results of the same quality as in Sec.~\ref{sec:ref} within a substantially larger basis set, it is relatively straightforward to test the internal consistency of the results obtained within the recommended grids. To this end, we recalculated all results within the aug-cc-pVTZ basis set~\cite{kendall1992electron} employing the coarse, normal, and fine quadratures recommended above for the same two proton velocities and the first five excited states. Extending the basis set from cc-pVDZ to aug-cc-pVTZ simultaneously adds higher-angular-momentum polarization functions and diffuse functions, both of which are important for describing electronic excited states, particularly those higher in the spectrum that acquire pronounced Rydberg character. At $v=6.3\,$a.u., the cross sections obtained with the coarse grid differ from those of the fine grid by 2.3\% on average across the five states, with a maximum deviation of around 4\% (unsigned relative errors). Between the normal and fine grids, the differences average 1.6\%, with the largest discrepancy below 3\%. At $v=1.0\,$a.u., the discrepancies among the three grids are even smaller. These discrepancies closely mirror those observed with the cc-pVDZ basis set and remain comfortably within the stated accuracy targets of the coarse (10\%) and normal (5\%) grids. This indicates that the convergence behavior and accuracy hierarchy of the recommended quadrature schemes are largely insensitive to the extension of the one-electron basis set, even when diffuse and higher-angular-momentum functions are added, and should therefore transfer reliably to production-quality basis sets.

In selecting the quadrature schemes and analyzing their accuracy, we relied on two representative proton speeds, $v=1\,$a.u. (proton energy $\approx 25\,$keV) and $v=6.3\,$a.u. ($\approx 1\,$MeV), which may appear somewhat specific. It is therefore useful to verify whether the conclusions reached thus far hold across intermediate collision velocities. Testing speeds significantly below $v=1\,$a.u. is of limited relevance here, because at proton energies well below $25\,$keV (particularly below $10\,$keV), trajectory deflection at small impact parameters, nuclear motion, and other factors increasingly limit the simple clamped-nuclei straight-line description of direct vertical excitation. At the same time, proton speeds above $v=6.3\,$a.u. ($E \gtrsim 1\,$MeV) are less relevant for future applications of demanding non-perturbative electronic-dynamics methods, because collisions in that energy range lie well within the perturbative regime accurately described by conventional momentum-space Born formulations and their generalizations. For intermediate speeds, however, it is worthwhile to check the consistency of the proposed grids; to this end, we repeated the calculations at $v=2, 3,$ and $5\,$a.u. ($\approx 100, 225,$ and $625\,$keV) for the same five excited states within the cc-pVDZ basis set. Averaged over all five states and the three intermediate velocities, the mean unsigned relative deviation between the coarse and fine grids is 2.2\%, with a maximum deviation of about 8\%. The differences between the normal and fine grids are, as expected, considerably smaller: 1.1\% on average and at most 3\% in the worst case. This confirms that the recommended quadratures maintain their accuracy targets across the entire intermediate velocity range and that the main conclusions are not sensitive to the two benchmark velocities originally chosen.

As a final note, we reiterate that the transition probabilities used to benchmark the grids in this work were obtained within a relatively simple first-order perturbative model. While the point-group symmetry reduction derived in Sec.~\ref{sec:group} carries over identically to exact time evolution, non-perturbative effects such as multi-state coupling at low velocities may alter the radial or angular smoothness of the excitation probabilities. We therefore recommend that future applications employing non-perturbative methods independently verify convergence across the recommended grid hierarchy (coarse, normal, and fine), at least for a representative low velocity or reduced basis set. Leveraging the grids and guidelines established here, such verification tests will necessarily be far less costly and exhaustive than an \emph{ab initio} grid search.

\section{Conclusion}
\label{sec:conclusion}

We have presented a systematic assessment of four-dimensional numerical integration schemes for computing orientation-averaged electronic excitation cross sections in proton-water collisions within the semiclassical impact-parameter approach. Combining Gauss-Chebyshev quadrature of the second kind (after a continuous mapping onto the semi-infinite radial domain $[0,\infty)$) for the impact parameter with various angular integration strategies, we benchmarked the schemes against converged reference calculations for the lowest singlet excited states of the water molecule.

Among the methods examined, applying Lebedev-Laikov quadrature to the orientation of the impact-parameter vector $\hat{\mathbf{s}}_0$ together with the equidistant trapezoidal rule for the velocity azimuth $\varphi_v$ provides the best balance of accuracy, systematic convergence, and computational efficiency. By contrast, higher-order Newton-Cotes integration on uniform angular product grids suffers from non-monotonic error behavior, offering only marginal gains over the trapezoidal rule, while another alternative scheme based on multicenter Becke partitioning converges more slowly and requires a larger number of trajectories for a given accuracy target. Preliminary tests with importance-sampled Monte Carlo, spherical $t$-designs on $S^3$, and velocity-first factorizations likewise offered no net advantage once molecular symmetry was taken into account. To reduce computational cost without sacrificing generality, we formalized trajectory-pool reduction for finite Abelian point groups directly from the symmetry transformation properties of the exact time-dependent propagator. We showed that reduction of the number of trajectories to be calculated by almost a factor of four is possible for water molecule starting with a properly chosen initial grid.

Based on these findings, we recommend four compact grids for proton-water collisions: a coarse grid with 220 symmetry-unique trajectories for 10\% relative accuracy, a normal grid 400 trajectories for 5\% accuracy, a fine grid with $600$ trajectories for 1\% accuracy, and a special grid with $100$ trajectories that achieves 10\% accuracy whenever dipole-forbidden excitations of A$_2$ can be omitted. Additional state-specific pruning of zero-probability trajectories reduces these counts further when a single symmetry channel is targeted. Tests across the five lowest singlet states, multiple collision velocities, and an extended basis sets confirm that these error bounds are insensitive to one-electron basis-set enlargement and transfer reliably across projectile speeds. Because our symmetry reduction relies solely on exact point-group invariance, these trajectory sets can be carried over directly to demanding non-perturbative simulations of proton-water collisions.

\backmatter

\bmhead{Supplementary information}

The online version contains supplementary information available at [to be inserted by the editorial staff].

\bmhead{Acknowledgements}

This work was supported by the National Science Centre, Poland, under research project 2024/54/E/ST4/00253. We gratefully acknowledge Poland’s high-performance Infrastructure PLGrid (HPC Centers: ACK Cyfronet AGH, PCSS, CI TASK, WCSS) for providing computer facilities and support within computational grants PLG/2026/019951.

\bmhead{Data Availability}

The data that support the findings of this study are available within the article and its supplementary information.

\bmhead{Author contribution}

M.M.K. developed the numerical framework, computational implementation, and carried out the calculations reported in this work. M.L. conceived the idea for this study, provided scientific supervision, and wrote the initial draft of the manuscript. Both authors contributed equally to the data analysis, interpretation of the results, and editing the final manuscript including tables and figures.

\section*{Declarations}

\bmhead{Conflict of interest}

The authors declare no conflict of interest.

\bibliography{sn-bibliography}

\end{document}